\documentclass[preprint,
]{revtex4-1}

\usepackage{amsmath, amsthm, amssymb, amsfonts, bm}
\usepackage{subcaption}
\usepackage{graphicx}
\graphicspath{{figures/}}
\usepackage[normalem]{ulem}

\draft 

\begin{document}

\title{Investigating the effect of profile shaping on Trapped Electron Mode turbulence in the Helically Symmetric eXperiment with global gyrokinetics}

\author{J. L. Marshall}
\email[]{julia.marshall@wisc.edu}
\affiliation{University of Wisconsin-Madison, Madison, WI 53706, United States of America}

\author{A. Ba\~{n}\'{o}n Navarro}
\affiliation{Max-Planck-Institut f\"ur Plasmaphysik, Boltzmannstraße 2, 85748 Garching, Germany}

\author{P. W. Terry}
\affiliation{University of Wisconsin-Madison, Madison, WI 53706, United States of America}

\author{A. M. Wright}
\affiliation{University of Wisconsin-Madison, Madison, WI 53706, United States of America}

\date{\today}

\begin{abstract}
    As the world's only quasi-helically symmetric (QHS) stellarator, the Helically Symmetric eXperiment (HSX) provides a unique testbed for investigating turbulent transport in low shear quasi-symmetric stellarators.  Global gyrokinetic simulations with the GENE-3D code are used, for the first time in HSX, to investigate how profile shaping affects turbulent heat and particle transport in HSX via the characterization of turbulence resulting from two profile sets. Case 1 has peaked electron density and temperature profiles and overlapping gradients. Case 2 has a density gradient that is strongly localized to the outer radius, allowing the temperature gradient to be dominant across the majority of the radial domain. Heat and particle transport are coupled in Case 1, whereas Case 2 exhibits radially separated transport and intermittent bursts of particle flux without corresponding bursts of heat flux. In both cases, the mode characteristics are consistent with $\nabla T$-driven Trapped Electron Modes (TEMs) driving the majority of the heat flux, whereas particle flux is consistent with $\nabla n$-driven TEMs at the edge of the Case 2 profiles, so the two modes may locally exist within the same plasma. These results also suggest that the gradient that is not globally dominant, $\nabla n$ in this case, may affect the characteristics of the turbulence present when it has locally dominant peaks. Further, zonal flows are present in both cases and correlated in time with changes in transport. These zonal flows provide a metric for future studies to further investigate the characteristics and saturation of $\nabla T$ and $\nabla n$-driven TEMs.
\end{abstract}

\maketitle 

\section{Introduction}\label{sec:intro}
    In magnetic confinement fusion, energy and particle confinement in the plasma must be sufficiently high to reach the densities, temperatures and confinement time required for reactor-relevant conditions. Cross-field transport arises from both neoclassical transport, associated with collisions and particle drifts, and turbulent transport driven by microinstabilities. One method for reducing neoclassical losses is quasi-symmetry, in which the magnetic field strength is approximately symmetric in the chosen magnetic coordinates  \cite{Helander2014}. For stellarators, optimization has been shown to successfully reduce neoclassical transport by reducing the fraction of unconfined particle orbits \cite{Beidler2021, Murakami2004, Canik2007}.  However, reducing neoclassical transport does not necessarily eliminate cross-field transport. In the absence of large neoclassical losses, turbulent transport can still produce significant heat and particle fluxes. Understanding the instabilities that drive this turbulence is therefore important for predicting confinement in optimized stellarators. One such instability is the trapped electron mode (TEM) \cite{Kadomtsev1971}, which is associated with significant heat and particle transport in quasi-symmetric stellarators \cite{Hegna2022}. TEMs are driven by background electron density and temperature gradients, which provide a source of free energy for the instability, and are sensitive to magnetic geometry, where they have been shown to be destabilized in regions of overlapping magnetic wells and unfavorable magnetic curvature \cite{Adam1976, Nordman1990, Lang2007, Casati2008}. Since these modes are dependent on the gradients and their radial locations, the shaping of radial temperature and density profiles is important for determining the transport that will result. 
    
    The Helically Symmetric eXperiment (HSX) provides a relevant case for studying TEMs in low-shear quasi-symmetric stellarators. HSX is a four-field-period quasi-helically symmetric (QHS) stellarator that has low magnetic shear \cite{Anderson1995}, where magnetic shear is defined at a radial location $x$ as $\hat{s} = \frac{x}{\iota}\frac{d \iota}{dx}$ for $\iota$ being the rotational transform. Low global magnetic shear is a broader feature of many optimized stellarators \cite{Sengupta2026, Beidler1990, Grieger1992}, not only HSX, but low shear can strongly affect turbulence by allowing modes to develop extended radial and parallel structures \cite{Faber2018}. Further, although the QHS configuration of HSX has been shown to substantially reduce neoclassical transport compared to symmetry broken configurations, significant anomalous transport has been measured experimentally \cite{Canik2007}. As a result, HSX has been used to study turbulent transport both experimentally \cite{Weir2015, Singh2024, Smoniewski2025} and through simulations \cite{Faber2015, Faber2018, Gerard2023}. In prior work, HSX has shown electron temperature profile resilience, meaning profiles do not change significantly with increased heating power, in $ 0.2< r/a < 0.4$ in experimental measurements \cite{Weir2015} and that experimental heat fluxes depend more strongly on the density gradient than the temperature gradient for a range of profiles and relative density and temperature gradients \cite{Smoniewski2025}.
    
    Both in HSX and elsewhere, gyrokinetic models are used to simulate plasma microturbulence by averaging over gyromotion that is much faster than the timescales for drift wave turbulence \cite{Krommes2012}. Previous gyrokinetic studies have shown that turbulence in HSX is dominated by $\nabla n$-driven TEMs \cite{Faber2015}, where $n$ is the density, which is consistent with the overlap of regions of unfavorable magnetic curvature and trapped particles. Furthermore, low magnetic shear has been shown to significantly affect saturated nonlinear heat flux in local, flux tube simulations of HSX, due to extended parallel mode structures that require multiple poloidal turns to accurately model in flux tube simulations \cite{Faber2018}.
    
    These prior gyrokinetic studies of HSX have employed a flux tube geometry, which uses a local, field-aligned domain representing a small region around a single magnetic field line \cite{Beer1995}. The flux tube approximation assumes that the gyroradius is small compared to the machine size, such that $1/\rho^*=a/\rho \gg 1$, where $a$ is the effective minor radius and $\rho$ is the gyroradius. If this local limit is not satisfied, modes can be comparable to or wider than the temperature gradient ($\nabla T$) or density gradient ($\nabla n$) peaks, causing growth rates and predicted fluxes to differ between global and local approximations due to finite-size effects \cite{Gorler2011, McMillan2010}. While the strong magnetic field in stellarators such as W7-X decreases the gyroradius and helps ensure that $\rho^*$ remains small compared to the machine size, making the flux tube approximation valid \cite{Sanchez2023}, HSX has a major radius of 1.2 m, an effective minor radius of 0.12 m, and operates at magnetic fields of 0.5--1 T \cite{Anderson1995}. As a result, the condition that $\rho^*$ is small may be violated in certain parameter regimes of HSX. At the same time, the moderate machine size of HSX makes global simulations more tractable because of the smaller computational domain required. Since prior gyrokinetic studies of HSX were completed \cite{Faber2015, Faber2018}, global stellarator gyrokinetic simulations with \textsc{GENE-3D} \cite{Maurer2020, Wilms2021} have become available. Global simulations also include non-local effects such as radial correlations, which are not captured in flux tube simulations. These developments now make it feasible to assess non-local effects in low-shear quasisymmetric stellarators and in machines such as HSX, which may not always satisfy the conditions necessary for the use of flux tube domains.
    
    In this paper, global gyrokinetic simulations are used, for the first time, to investigate the effects of experimentally achievable profile shaping on TEM-driven turbulent transport in the QHS configuration of HSX. Two profile sets are compared: Case 1 featuring strongly peaked density and temperature profiles, and Case 2 characterized by a flat-topped density profile. Through global and local linear and nonlinear simulations, the turbulence resulting from these profiles has been characterized. It is found that profile shaping can shift HSX turbulence, changing the balance of heat and particle transport, producing substantially larger electron heat transport than particle transport for Case 2, despite both normalized gradients changing by a similar factor. Zonal flows were also investigated, finding zonal flow structures in both simulations, but with weak shearing rates. The temporal and spatial relationships between fluxes and zonal flows do suggest that they have an impact on the turbulence. Further, both $\nabla n$ and $\nabla T$ TEMs are identified.

    This paper is organized as follows: Section \ref{sec:discharge} describes the experimental profiles used for these simulations. The methods used in the numerical modeling are described in Section \ref{sec:methods}. Then, the results of the linear global gyrokinetic simulations are presented in Section \ref{sec:global_lin}, followed by the results of the linear local gyrokinetic simulations in Section \ref{sec:fluxtube}. Section \ref{sec:global} describes the results of the global nonlinear simulations and makes a comparison between these results and the linear calculations. These results are discussed, and conclusions are presented in Section \ref{sec:conclusions}.

\section{Details of Experimental Profiles}\label{sec:discharge}
\begin{figure}[htp!]
            \begin{subfigure}{\linewidth}
                \includegraphics[width=0.7\linewidth]{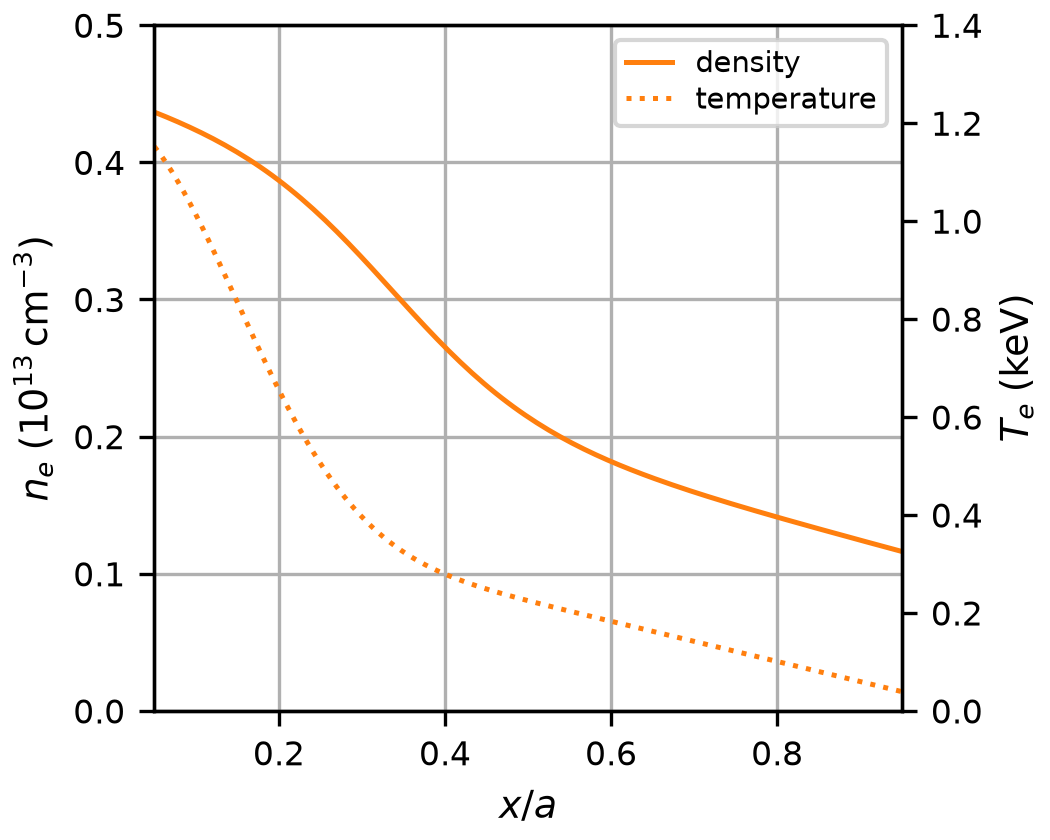}
            \end{subfigure}
            \hfill
            \begin{subfigure}{\linewidth}
                \includegraphics[width=0.7\linewidth]{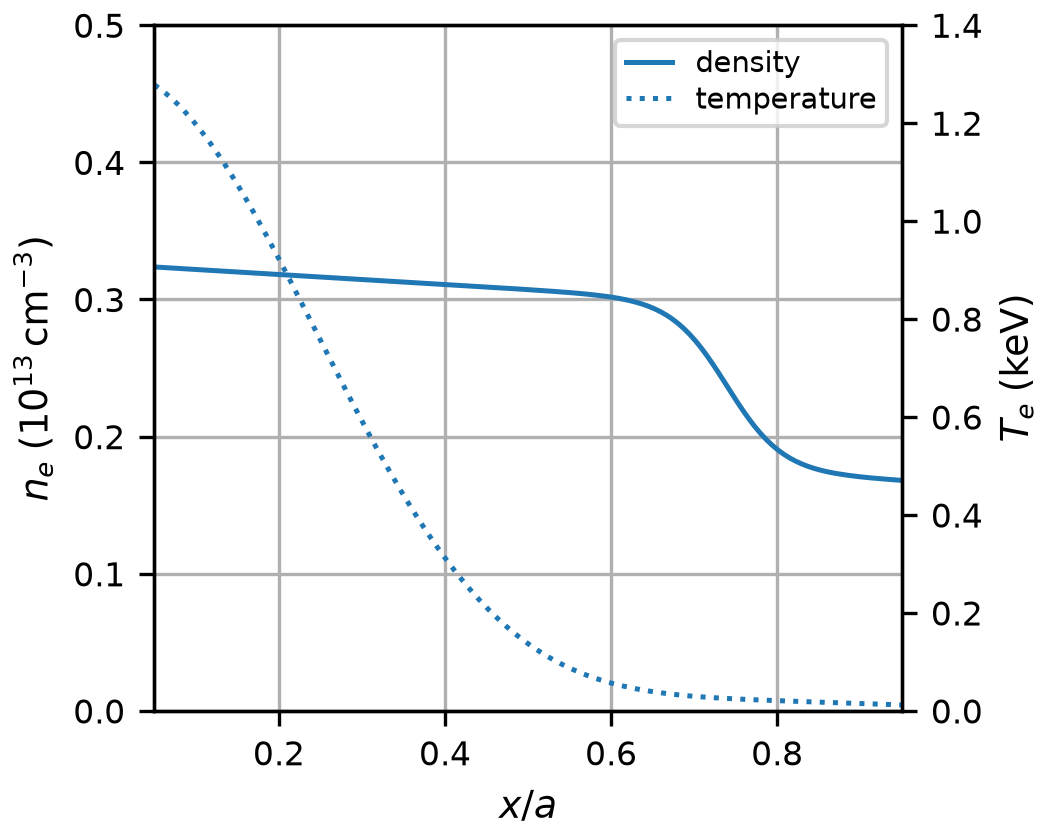}
            \end{subfigure}
            \caption{Electron temperature ($T_e$, \textit{dotted lines}) and density ($n_e$, \textit{solid lines}) profiles for Case 1 (\textit{top, orange}) and Case 2 (\textit{bottom, blue}), with radial position ($x$) normalized to the effective minor radius, $a$.}
            \label{fig:profiles}
        \end{figure}

This work considers temperature and density profiles that are motivated by profiles observed in HSX during density ramping experiments using the QHS configuration. The electron density and temperature profiles are shown in Figure \ref{fig:profiles}. Because of poor coupling between the electrons, which are heated, and the ions in HSX, the latter remain cold with a maximum temperature of $\sim$ 50 eV. As such, the contribution of Ion Temperature Gradient (ITG) modes to the overall fluxes is negligible. For reference, the initial ion temperature and density profiles used for each are shown in Appendix \ref{sec:ions}.
    
\begin{figure}[htp!]
            \begin{subfigure}{\linewidth}   
                \includegraphics[width=0.7\linewidth]{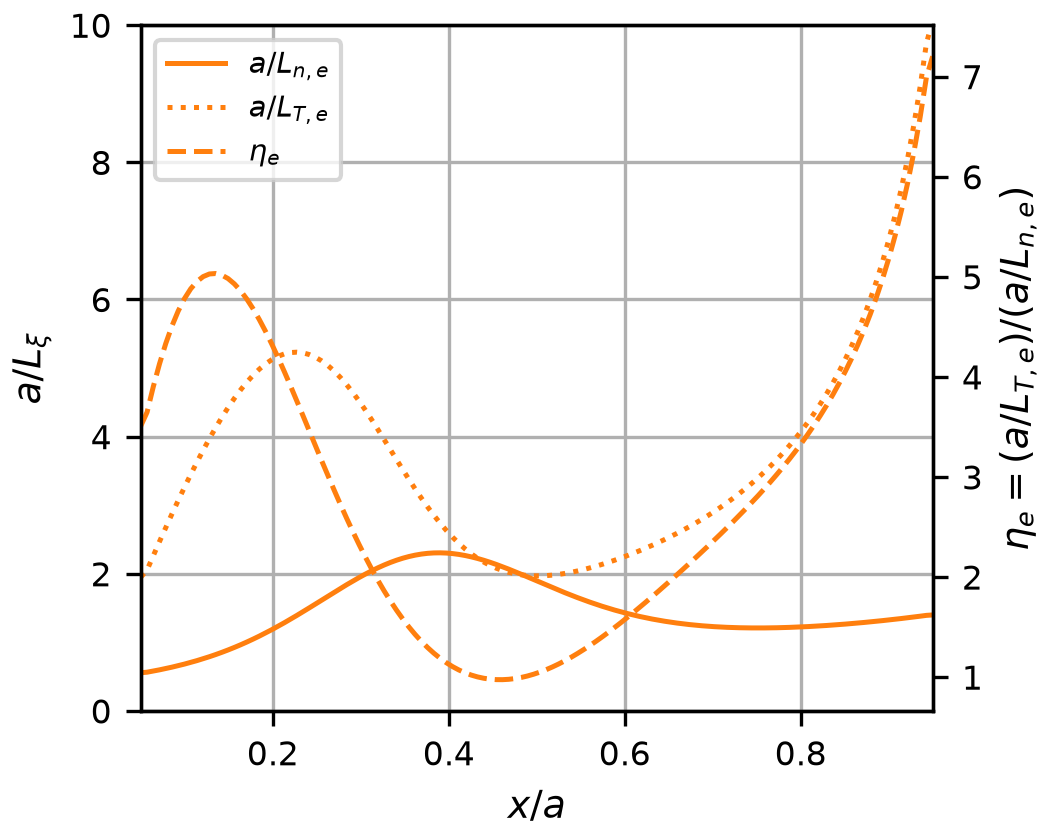}
            \end{subfigure}
            \hfill
            \begin{subfigure}{\linewidth}
                \includegraphics[width=0.7\linewidth]{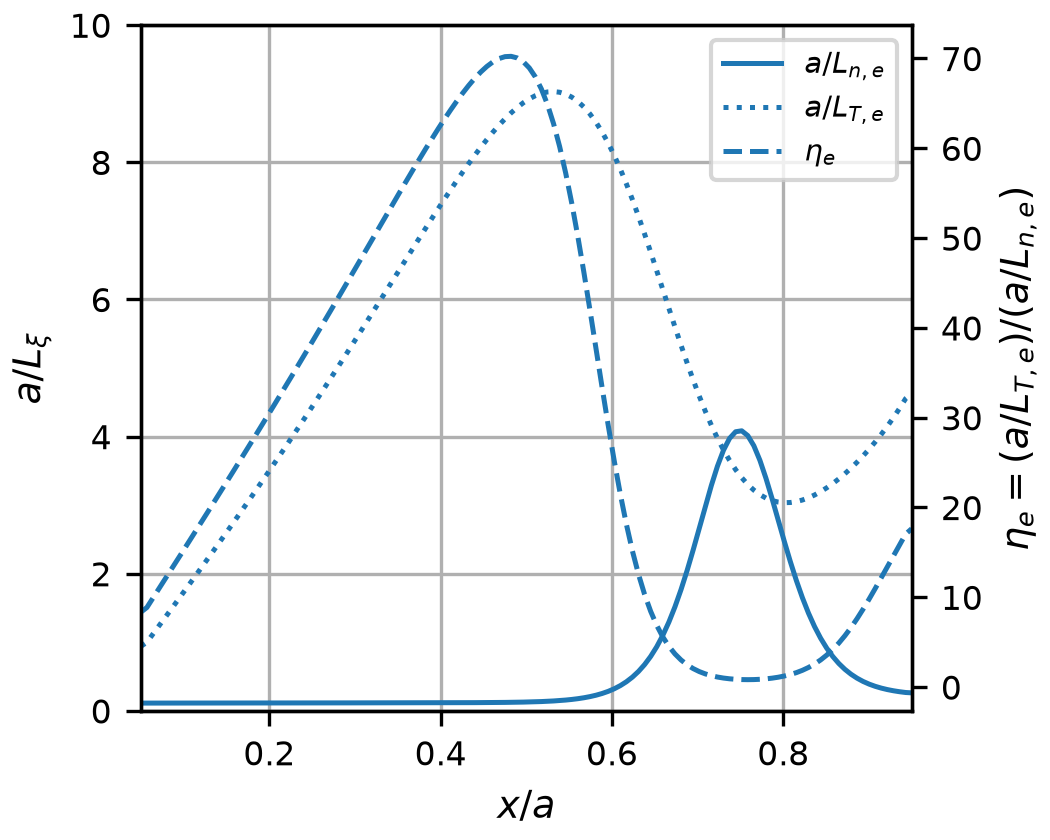}
            \end{subfigure}
            \caption{Normalized electron temperature ($T_e$, \textit{dotted lines}) and density ($n_e$, \textit{solid lines}) gradients for Case 1 (\textit{top, orange}) and Case 2 (\textit{bottom, blue}), with radial position ($x$) normalized to the effective minor radius, $a$. The ratio $\eta_e = (a/L_T) / (a/L_n)$ is shown in dashed lines, where in Case 2 this ratio is much larger and therefore the axis is on a different scale.}
            \label{fig:gradients}
        \end{figure}

These profiles were chosen for the differences in their shaping, resulting in strong gradients at different radial locations for each profile case. Case 1 has both peaked density and temperature profiles, while Case 2 has a flat-topped density profile and peaked temperature profile. The normalized gradients, which are a free energy source for microinstabilities, are shown in Figure \ref{fig:gradients}, where $L_{\xi}=\frac{1}{\xi}\frac{d \xi}{dx}$ for $\xi$ representing a quantity such as temperature or density and $dx$ referring to a derivative in the radial direction $x$. Radial positions are normalized by $a$, the effective minor radius. The differences in shaping considered in these profiles result in shifted radial locations of their normalized gradients, particularly the drive due to the density gradient. Notably, the peaking of the normalized density gradient is at the radial position $x/a$ = 0.39 and 0.75 for Case 1 and Case 2, respectively. The normalized temperature gradients peak at $x/a$ = 0.23 and 0.53, respectively. In Case 1, this is a local maximum, as the global maximum is at the outer edge of the simulation domain ($x/a=0.9$). The large normalized gradient is near the edge of the plasma, where the density and temperature are low and therefore this global maximum is less important than the peak at $x/a$ = 0.23.
    
    Of these two profile sets, Case 1 has overlapping density and temperature gradients. Case 2, has $a/L_n$ that is localized to an outer radius at $x/a$ = 0.75. This localization then allows $a/L_T$ to be by far the largest gradient at the mid-radius of the plasma. These differences in normalized gradients enable a comparison between two potential turbulence regimes in HSX, which are characterized by their density profiles and the relative overlap of the temperature and density gradients.

\section{Methods}\label{sec:methods}
    Linear and nonlinear simulations were performed using the stellarator global gyrokinetic code \textsc{Gene-3D} \cite{Maurer2020, Wilms2021}. The analysis of these simulations was supported by additional flux tube gyrokinetic simulations for local linear analysis, performed with \textsc{GENE} \cite{Jenko2000, Germaschewski2021}. Both \textsc{Gene-3D} and \textsc{GENE} solve the coupled gyrokinetic Vlasov-Maxwell equations using a $\delta f$ approach. \textsc{GENE-3D} and \textsc{GENE} use a field aligned coordinate system, with $x$, $y$ and $z$, but \textsc{GENE} uses a Fourier representation for $y$ while \textsc{GENE-3D} uses a real space representation. The radial coordinate is $x = a\rho_{tor}$,  with $a$ being the minor radius and $\rho_{tor}=\sqrt{\Phi_{tor}/\Phi_{edge}}$, for the toroidal flux $\Phi_{tor}$. The binormal and parallel coordinates are $y = \sigma_{B_p}C_y \alpha$ and $z = \sigma_{B_p} \theta^*$. The sign of the poloidal magnetic field is given by $\sigma_{B_p}$ and $C_y=x_0/|q_0|$. Here, $\theta^*$ is the PEST poloidal angle \cite{Li2016}, and the field line label is given by $\alpha = q \theta^* - \phi$. The safety factor is denoted by $q$, and $q_0$ is the value of $q$ taken at the center of the domain.

    All simulations, including local and global simulations, were initialized with magnetic geometry from the 3D MHD magnetic equilibrium code \textsc{GVEC} \cite{Hindenlang2026} and the profiles described in Section \ref{sec:discharge}. These are collisionless electromagnetic simulations and include kinetic ion and electron species. For both linear and nonlinear global simulations, values are normalized by reference values for temperature, magnetic field, and density, with a reference mass being chosen as the ion mass for hydrogen ions. Reference values for global simulations are taken at the center of the $x$ domain and at the radial position of the flux tube for local simulations. The radial domain was centered at $x_0=0.5$ and spanned $x/a \in [0.05,\,0.95]$, which includes a buffer region of 0.05 on either end. The simulation domain spanned one field period, and so nearly one quarter of the plasma volume was simulated.
    Convergence studies were performed for both the spatial and velocity space resolutions. Inclusive of these convergence tests, the global nonlinear simulations required approximately $2.7\times10^6$ CPU hours to complete on the NERSC supercomputer Perlmutter. 
    
\section{Global Linear Analysis}\label{sec:global_lin}
    Linear global simulations were performed to calculate the fastest growing mode in each case. Both linear simulations---Case 1 and Case 2---were completed with the same resolution: $N_x \times N_y \times N_z \times N_{v_\parallel} \times N_\mu = 128 \times 128 \times 128 \times 64 \times 64$, with velocity-space $v_{\parallel} \in [-5,5]$ and $\mu \in [0,26]$, in normalized units. Here, $\mu$ is the magnetic moment given by $\mu=mv^2_{\perp}/2B_0$.
    
\begin{figure}[htp!]
        \includegraphics[width=0.7\linewidth]{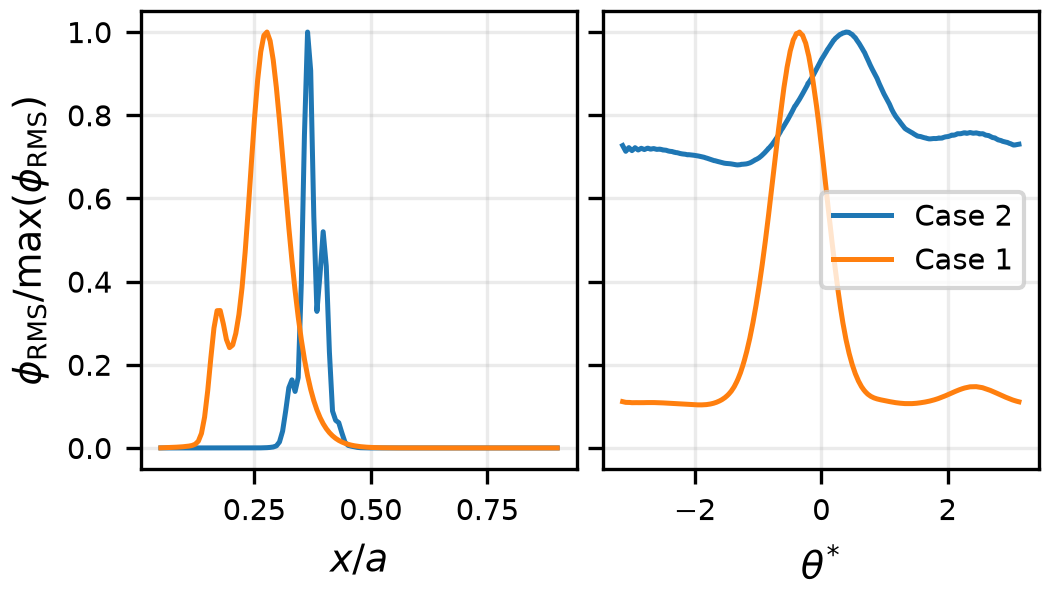}
        \caption{Root mean square of electrostatic potential fluctuations ($\phi_{RMS}$), normalized to the maximum, with respect to the normalized radial position ($x/a$, \textit{left}) and PEST poloidal angle ($\theta^*$, \textit{right}) for Case 1 (\textit{orange lines}) and Case 2 (\textit{blue lines}) profiles.}
        \label{fig:linear_phi_rms}
    \end{figure}

    The resulting modes are summarized for each profile case in Table \ref{tab:global_linear_modes} by their binormal wavenumber $k_y$, growth rate $\gamma$, frequency $\omega$, and location, both radially and poloidally. The Case 2 profiles have a higher linear growth rate than Case 1 for the fastest growing mode. Even though the mode occurs at a higher $k_y$, it does not necessarily have an impact on nonlinear transport, as will be seen in the accompanying nonlinear simulations in Section \ref{sec:global}. Figure \ref{fig:linear_phi_rms} shows the root mean square (RMS) of the perturbed electrostatic potential for both simulations with respect to $x/a$ and $\theta^*$, averaged over all other coordinates. The peak of $\phi$ is in a region where $a/L_T$ is greater than $a/L_n$ for both cases, but the ratio of the two is an order of magnitude larger in Case 2. In Case 1 the mode is localized at the peak of $a/L_T$. Both modes propagate in the electron diamagnetic drift direction, suggesting this is an electron mode, i.e., Electron Temperature Gradient Modes (ETG) or TEMs.
    
    \begin{table}[htbp]
        \caption{Summary of the fastest growing global linear modes for both profile cases. Growth rates and frequencies are reported in $s^{-1}$, while $k_y$ is reported in cm$^{-1}$. The location of the mode is reported in terms of ($x/a$, $\theta^*$).}
        \label{tab:global_linear_modes}
        \begin{ruledtabular}
        \begin{tabular}{lcccc}
            & $\gamma$ [$s^{-1}$]
            & $\omega$ [$s^{-1}$]
            & $k_y$ [cm$^{-1}$] 
            & ($x/a$, $\theta^*$)\\
            \hline
            Case 1 
            & $0.94\times10^6$& $-1.45\times10^6$& 8.67 
            & (0.28, - 0.40) \\
            Case 2 
            & $1.10\times10^6$& $-2.04\times 10^6$& 18.66 
            & (0.37, + 0.40) \\
        \end{tabular}
    \end{ruledtabular}
    \end{table}

\section{Local Linear Analysis}\label{sec:fluxtube}
    For a comparison between the linear local and global modes, linear flux tube simulations were performed using \textsc{GENE}. Three radial positions were chosen and used for each profile set: $x/a$ = 0.3, 0.5, and 0.75. These regions were chosen to capture the largest differences in gradient drive between the profiles. The ratio of the temperature and density gradient for each location is summarized in Table \ref{tab:eta_profiles}. At each radial location, a $k_y$ scan was performed with the resolution $N_x \times N_z \times N_{v_\parallel} \times N_\mu = 64 \times 128 \times 48 \times 16$.

    \begin{table}
        \caption{Variation of the ratio between the normalized density and temperature gradients, $\eta = \frac{(a/L_T)}{(a/L_n)}$, for Case 1 and Case 2 at the three radial positions used for linear local simulations.}
        \label{tab:eta_profiles}
            \begin{ruledtabular}
                \begin{tabular}{ccc}
                $x/a$ & Case 1 $\eta$ & Case 2 $\eta$ \\
                \hline
                0.3  & 2.3 & 46.6 \\
                0.5  & 1.0 & 69.3 \\
                0.75 & 2.8 & 0.8  \\
                \end{tabular}
            \end{ruledtabular}
    \end{table}
    
\begin{figure}[htp!]
        \includegraphics[width=0.7\linewidth]{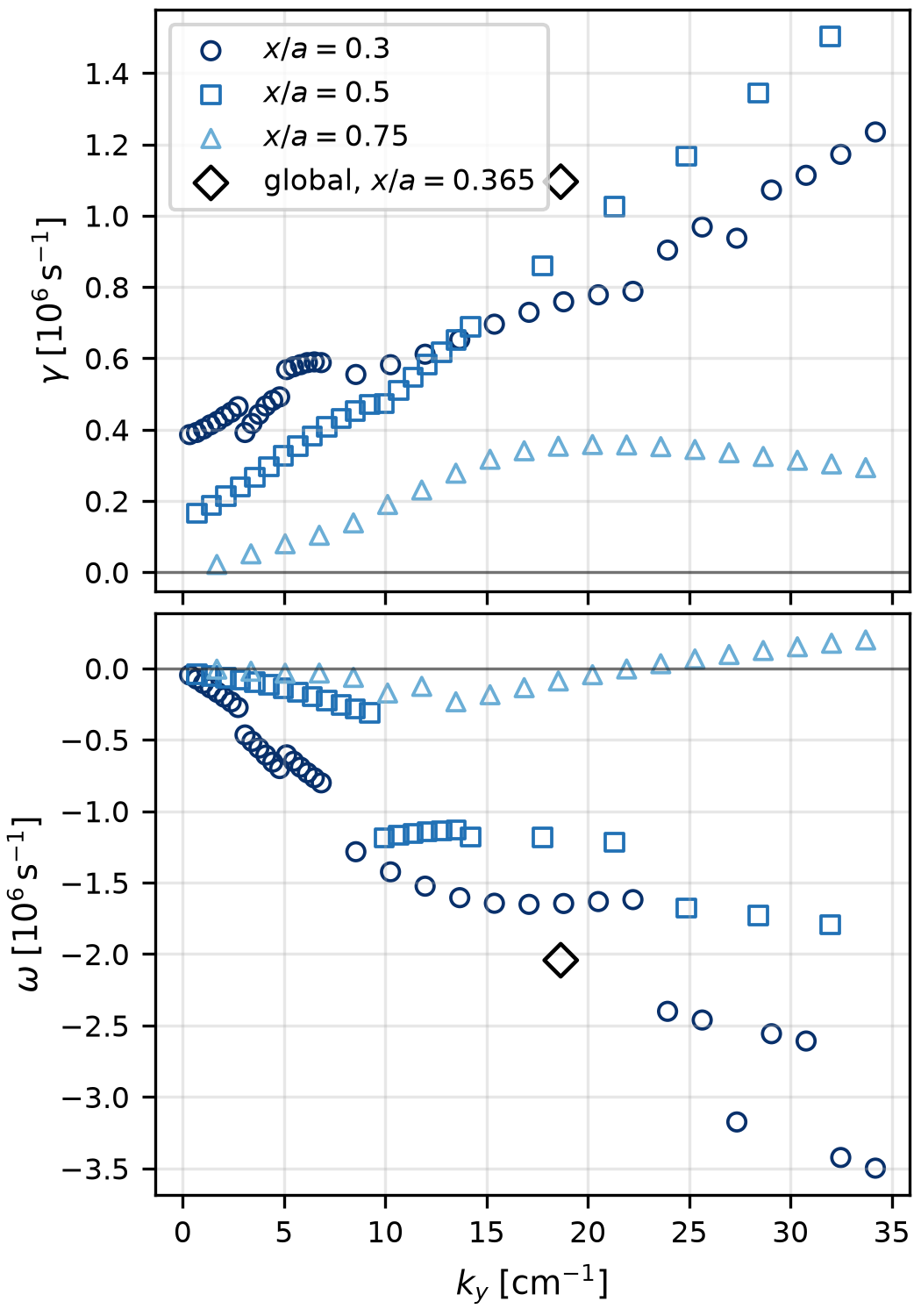}
        \caption{Linear dispersion relations comprised of growth rate ($\gamma$, \textit{top}) and  frequency ($\omega$, \textit{bottom}) for the Case 2 profiles at radial locations $x/a$ = 0.3 (\textit{circles}), 0.5 (\textit{squares}), and 0.75 (\textit{triangles}) compared to the global linear peak (\textit{diamond}).}
        \label{fig:pl_dispersion}
    \end{figure}

\begin{figure}[htp!]
        \includegraphics[width=0.7\linewidth]{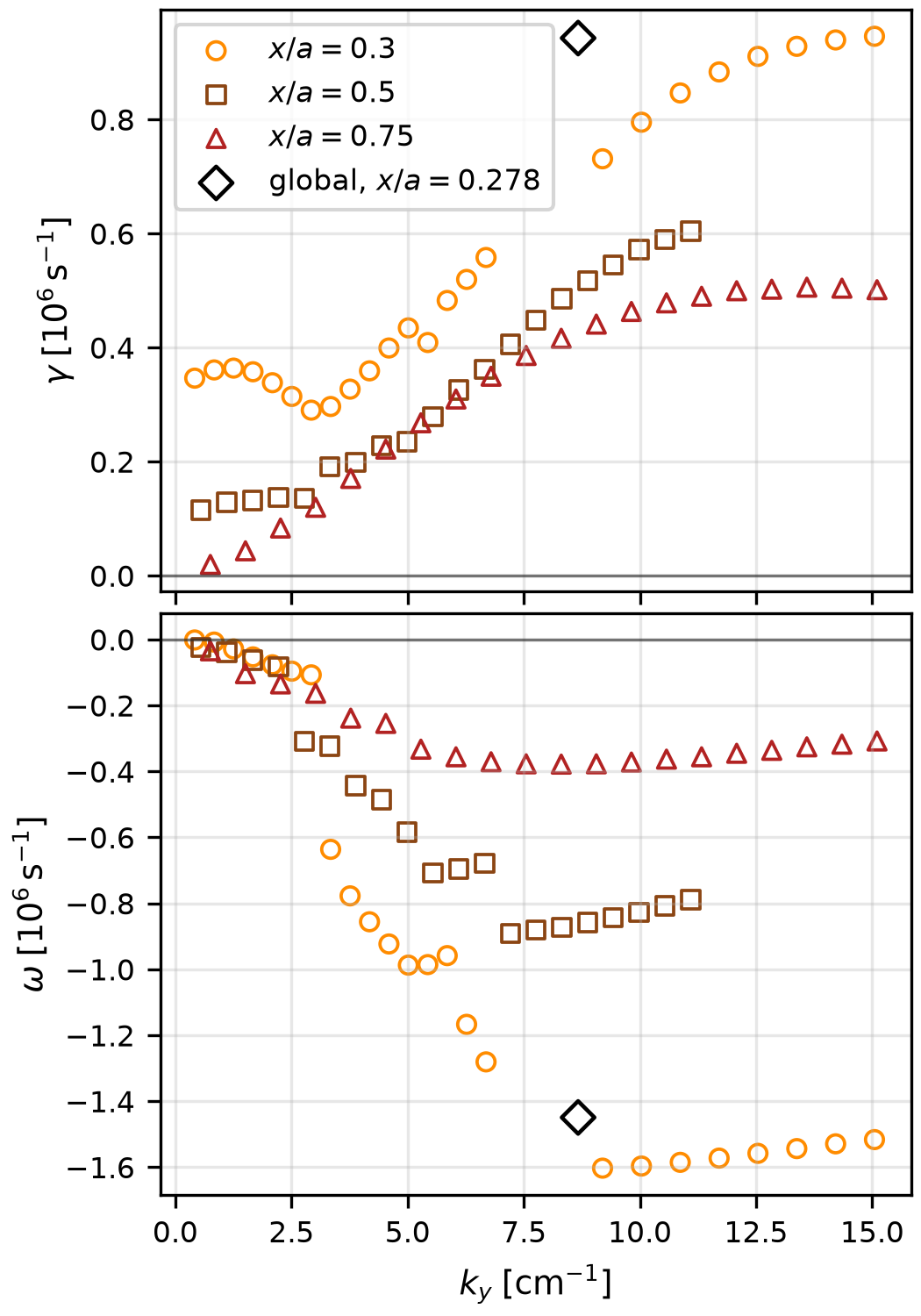}
        \caption{Linear dispersion relations comprised of growth rate ($\gamma$, \textit{top}) and  frequency ($\omega$, \textit{bottom}) for Case 1 at radial locations $x/a$ = 0.3 (\textit{circles}), 0.5 (\textit{squares}), and 0.75 (\textit{triangles}) compared to the global linear peak (\textit{diamond}).}
        \label{fig:peaked_dispersion}
    \end{figure}

    Figure \ref{fig:peaked_dispersion} shows the linear dispersion relations at each radial location for Case 1. At the innermost flux tube, $x/a$ = 0.3, there is a local peak in linear growth rates with $k_y < 2.5$ cm$^{-1}$. This local peak where $k_y < 2.5$ cm$^{-1}$ is also present, though with lower growth rates at $x/a$ = 0.5. Figure \ref{fig:pl_dispersion} shows the linear dispersion relations at each radial location for the Case 2 profiles. This low-$k_y$ trend is not present in the profile dispersion relations for Case 2. As compared to the Case 1 dispersion relation, the Case 2 peak growth rates are both larger and shift to higher values of $k_y$.
    
    Linear global simulations produce a single growth rate, which is associated with the fastest growing mode. This is represented by a black diamond on Figures \ref{fig:pl_dispersion} and \ref{fig:peaked_dispersion}. In both cases the global linear modes have a 35\% higher growth rate than the local linear modes.
    This divergence is expected, given $1/\rho^*$ = 67 for Case 1 and 86 for Case 2, whereas $1/\rho^*$ of more than $\sim$200 is typically needed to approach the flux tube limit \cite{McMillan2010, Villard2010}.
    Good agreement between local and global linear growth rates has been found in studies of LHD and W7-X \cite{Sanchez2021, Wilms2021} where typical $1/\rho^*$ values are approximately 200 \cite{Komori2006} and 250 \cite{SunnPedersen2017}, respectively.
    
    In prior studies of global and local linear gyrokinetics, the convergence of the flux tube growth rate to that predicted by a global simulation has been seen to be sensitive to both $\rho^*$ and the width of the gradient, where larger values of $\rho^*$ or narrower gradient widths predict lower growth rates using global simulations \cite{McMillan2010, Villard2010}.
    Additionally, the local simulations experience only the gradients and magnetic geometry at one radial location, whereas the global modes are not localized to one flux surface and can peak wherever the drive for the modes is strongest. This is seen in Figure \ref{fig:linear_phi_rms}, where the linear global modes can extend across the radial domain, experiencing different gradients, which are higher at other radial locations and could be contributing to higher growth rates. Moreover, these differences provide additional motivation to use global nonlinear simulations to study the turbulence predicted for these two profile sets.

\section{Global Nonlinear Analysis}\label{sec:global}

    Nonlinear global simulations were performed using the same equilibrium magnetic field and profiles as the simulations described in Sections \ref{sec:fluxtube} and \ref{sec:global_lin}. For Case 1, the simulations were performed with the resolution $N_x \times N_y \times N_z \times N_{v_\parallel} \times N_\mu = 128 \times 128 \times 128 \times 64 \times 64$, and with velocity-space $v_{\parallel} \in [-5,5]$ and $\mu \in [0,26]$ in normalized units. Case 2 used the same resolution, except for the velocity space, which used $N_{v_\parallel} \times N_\mu = 48 \times 16$ and $\mu \in [0,13]$. As with the linear global simulations, one field period was simulated, covering a quarter of the full plasma volume and convergence tests were performed with respect to the resolution and velocity space parameters. As in the linear case, collisionless electromagnetic simulations with kinetic ions and electrons are performed.
    
\begin{figure}[htp!]
                \begin{subfigure}{\linewidth}  
                    \includegraphics[width=0.7\linewidth]{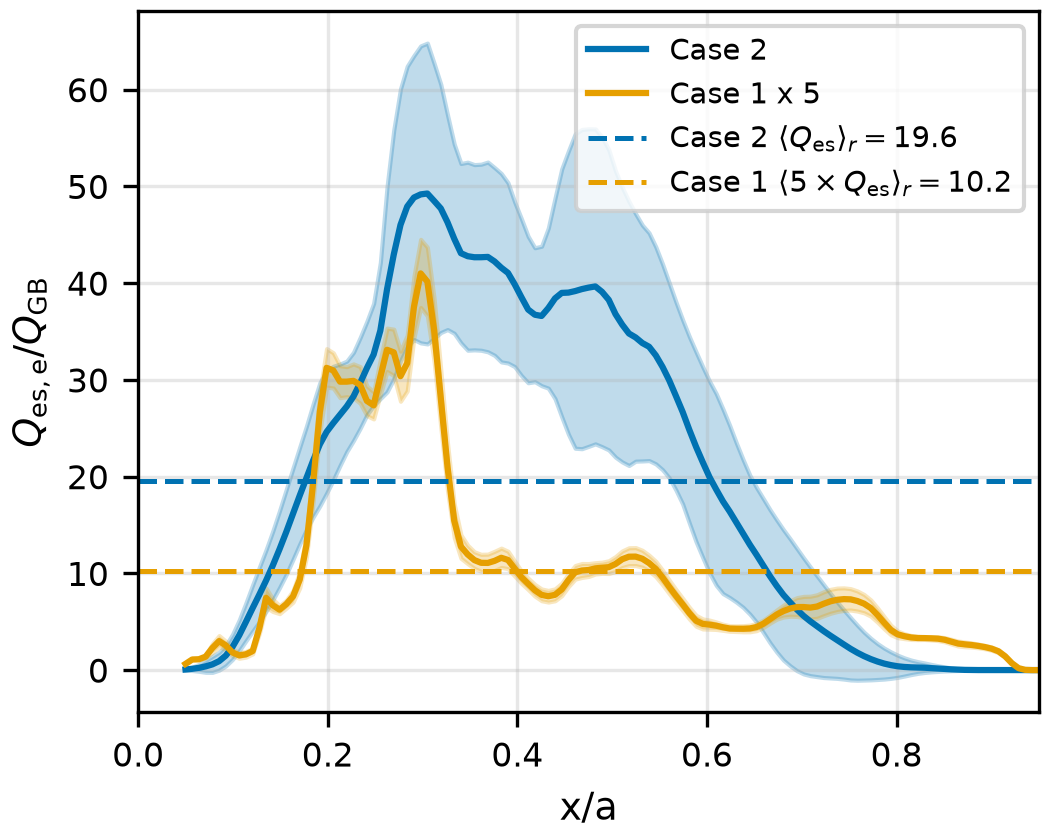}
                \end{subfigure}
                \hfill
                \begin{subfigure}{\linewidth}
                    \includegraphics[width=0.7\linewidth]{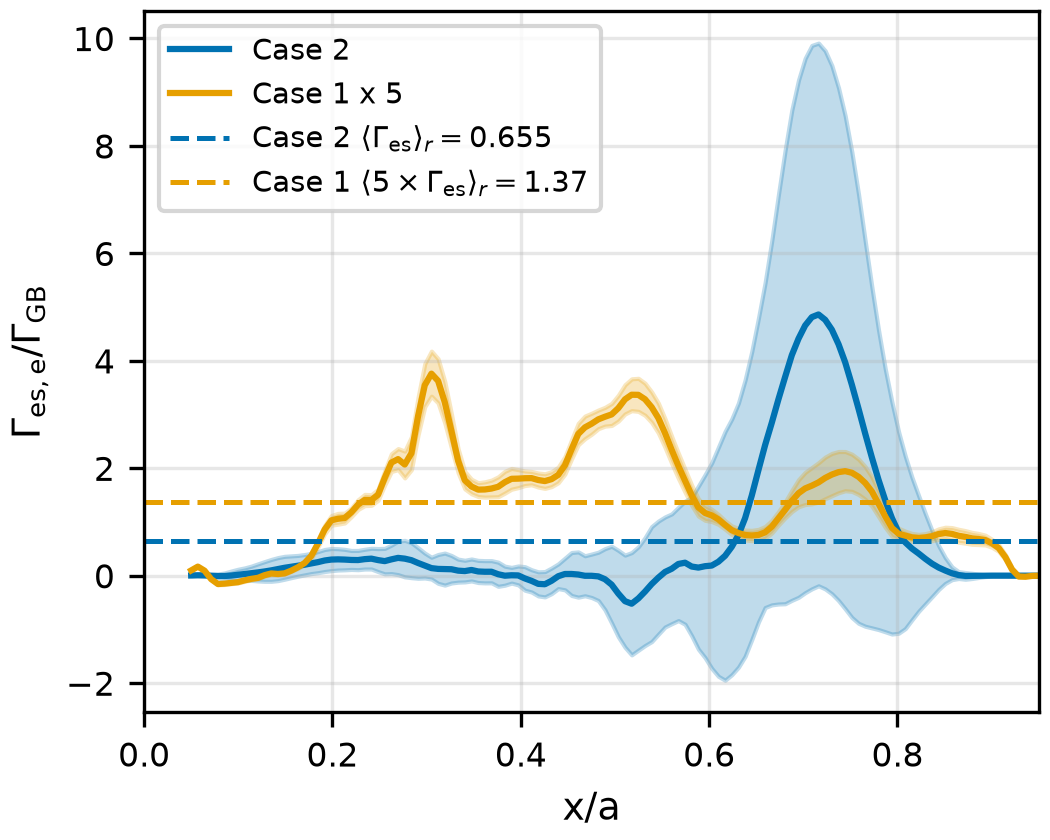}
                \end{subfigure}
                \caption{Electrostatic electron heat flux ($Q_{es,e}$, \textit{top}) and particle flux ($\Gamma_{es,e}$, \textit{bottom}) profiles averaged over the quasi-stationary state for Case 1 (\textit{orange lines}) and Case 2 (\textit{blue lines}) profiles. Error is computed using a binned statistical mean and is represented by the shaded region. For Case 1, the flux is scaled by a factor of five. Quantities are normalized by the gyro-Bohm fluxes,  $Q_{GB} = n_{ref}c_{ref}T_{ref}(\rho_{ref}/a)^2$ and $\Gamma_{GB} = n_{ref}c_{ref} (\rho_{ref}/a)^2$.}
                \label{fig:flux_profiles_combined_es}
            \end{figure}

    The electrostatic components of the electron heat ($Q_{es,e}$) and particle ($\Gamma_{es,e}$) fluxes were calculated, and the radial profiles of those fluxes are shown in Figure \ref{fig:flux_profiles_combined_es}. Following a linear growth phase, the system reaches a quasi-stationary state, where quantities fluctuate around a mean value. The simulations considered in this work were run until the system reached this quasi-stationary state, and then quantities such as fluxes reported here are calculated by averaging in that quasi-stationary state. Heat fluxes and particle fluxes are in gyro-Bohm units and are normalized by  $Q_{GB} = n_{ref}c_{ref}T_{ref}(\rho_{ref}/a)^2$ and $\Gamma_{GB} = n_{ref}c_{ref} (\rho_{ref}/a)^2$, respectively. The radial component of the particle flux is calculated as $\Gamma_{es} = -\langle \frac{\partial \phi}{\partial y} ~n\rangle$ and the radial component of the heat flux is calculated as $Q_{es} = -\langle \frac{\partial \phi}{\partial y} ~p\rangle$, for $p$ being the pressure, with $\langle \cdot \rangle$ representing the time average over the cross-phase of the two fluctuating quantities. Therefore, it is generally not only the presence of temperature and density fluctuations that matter, but their phase with relation to electrostatic potential fluctuations. Because of its pressure dependence, $Q_{es}$ depends on both temperature and density fluctuations. These simulations include electromagnetic effects, and the electromagnetic heat and particle fluxes are two orders of magnitude smaller than the electrostatic components demonstrating that the dominant contribution to transport is electrostatic. The Case 2 profiles result in higher radially averaged electrostatic electron heat transport, with $\langle Q_{es,e} / Q_{GB} \rangle_{x/a}$ = 19.6. In contrast, for Case 1 $\langle Q_{es,e} / Q_{GB} \rangle_{x/a}$ = 2.0. The difference in radially averaged electrostatic electron particle transport is smaller. For Case 2, $\langle \Gamma_{es,e} / \Gamma_{GB} \rangle_{x/a}$ = 0.66, while for Case 1 $\langle \Gamma_{es,e} / \Gamma_{GB} \rangle_{x/a}$ = 0.27. Case 2 therefore has nearly 10 times the normalized heat flux but only 2.4 times the normalized particle flux of Case 1. The particle flux resulting from the Case 2 profiles is more localized to the region where $a/L_n$ is strongly peaked. As expected, the localization and spatial location of the gradients affect the magnitude and radial distribution of the two transport channels differently, despite both $a/L_n$ and $a/L_T$ increasing by a factor of $\sim$ 2 in both cases.

    In both $Q_{es,e}$ and $\Gamma_{es,e}$, the radial peaks of the fluxes are significantly lower for Case 1, so these fluxes are scaled by 5 to compare the radial structure more clearly. The electrostatic heat flux for Case 1 is primarily in the region $x/a$ = 0.17--0.35, with a peak at $x/a$ = 0.3, which only partially overlaps with a peak in electrostatic particle flux $\Gamma_{es,e}$ at $x/a$ = 0.3. At the mid-radius and $x/a$ = 0.75, the radial peaks in $Q_{es,e}$ align with the peaks in $\Gamma_{es,e}$. 
        
    The Case 2 electrostatic heat flux is higher over a wider radial extent, from $x/a$ = 0.18--0.60, which is a region more strongly dominated by $a/L_T$, as $a/L_n$ is negligible until the edge of the simulation domain. The largest radial peak of $Q_{es,e}$ is at $x/a$ = 0.3. Both $\Gamma_{es,e}$ and $a/L_n$ do not peak until outside of $x/a$ = 0.7, which is radially further outward than the majority of the heat flux. The separation of $\nabla n$- and $\nabla T$-driven transport in the same global simulation is present in Case 2, while the value of $\eta$ in Case 1 is too high to be dominated by $\nabla n$-driven transport anywhere in the radial domain, as shown in Table \ref{tab:eta_profiles} and when looking at $\eta$ in Figure \ref{fig:gradients}, where $\eta > 1$ except in a very small region.
    
    In both cases, the results suggest that substantially higher electron heat transport can occur in HSX in regions where the density gradient is weak, and this transport is driven by $\nabla T$-driven TEMs. For Case 2, the heat and particle flux profiles in combination with the gradient profiles suggest both $\nabla n$- and $\nabla T$-driven transport. By comparison, the lower heat flux for Case 1 occurs where the density and temperature gradients overlap more strongly. However, both temperature and density profiles differ between these simulations.

    \begin{figure}[htp!]
        \includegraphics[width=0.7\linewidth]{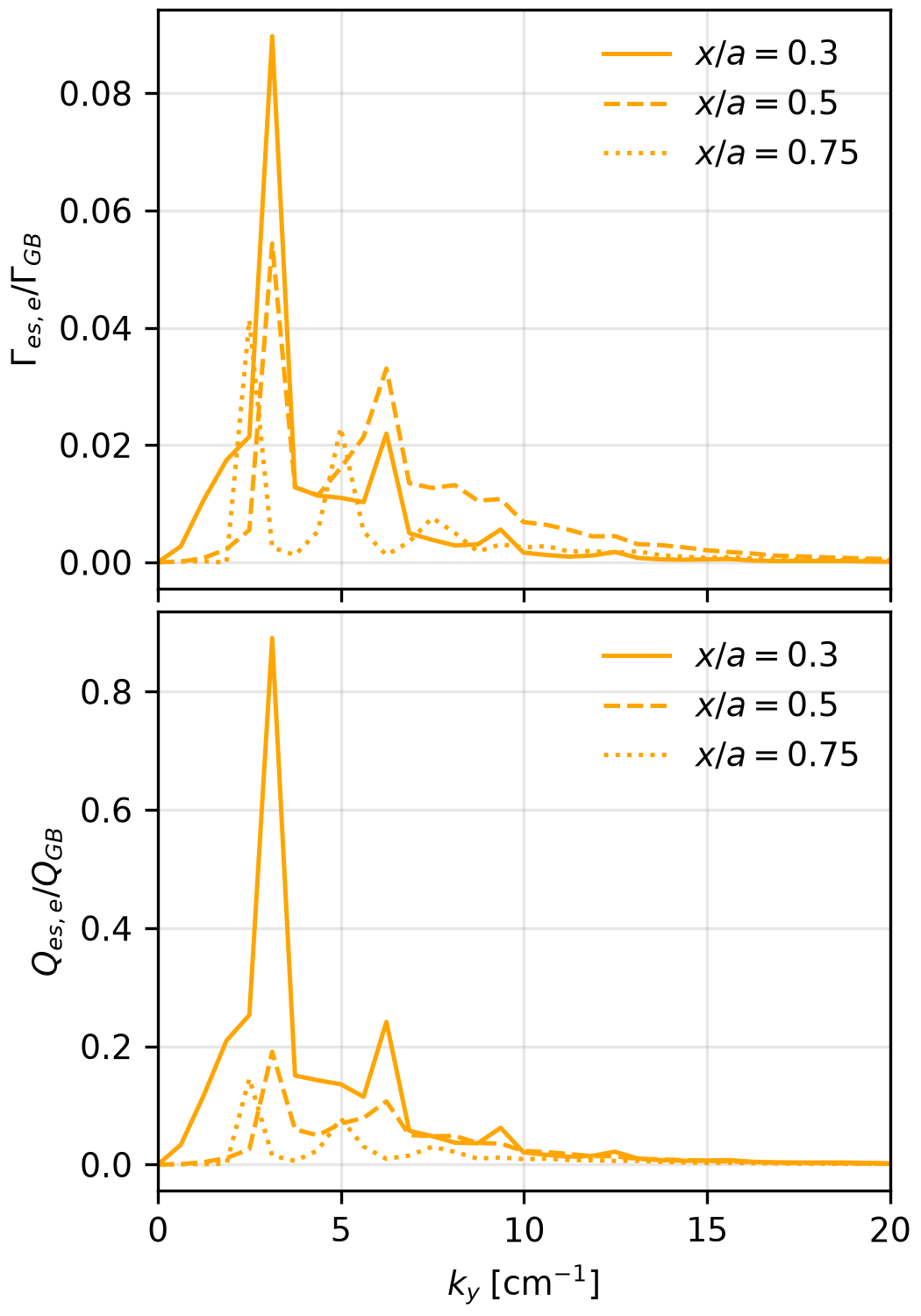}
        \caption{Flux spectra at three radial locations from global nonlinear simulations: $x/a$ = 0.3 (\textit{solid line}), 0.5 (\textit{dashed line}) and 0.75 (\textit{dotted line}) for Case 1.}
        \label{fig:localized_flux_spectra_peaked}
    \end{figure}
    
    \begin{figure}[htp!]
            \includegraphics[width=0.7\linewidth]{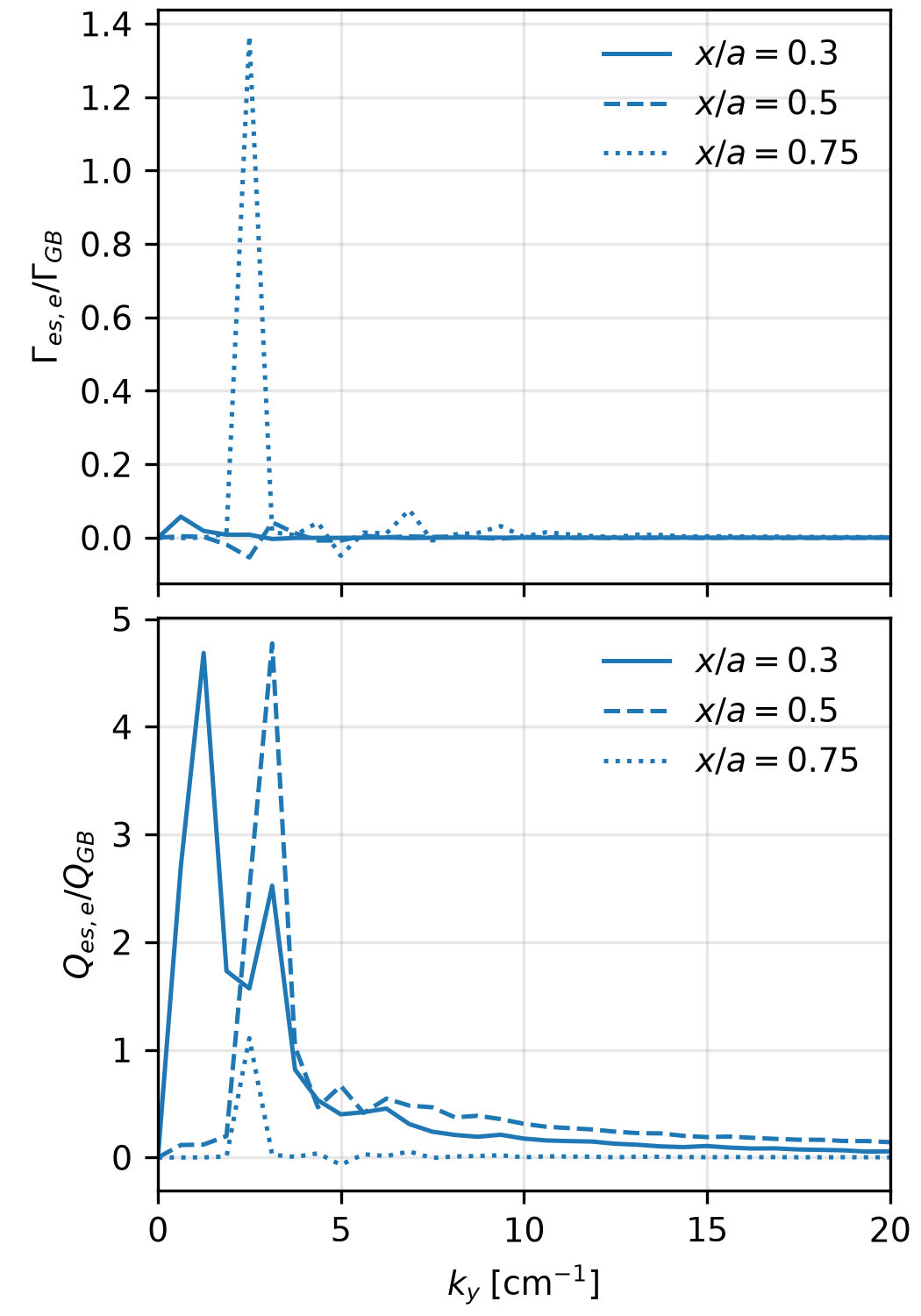}
            \caption{Flux spectra at three radial locations  from global nonlinear simulations: $x/a$ = 0.3 (\textit{solid line}), 0.5 (\textit{dashed line}) and 0.75 (\textit{dotted line}) for Case 2.}
            \label{fig:localized_flux_spectra_pedestal}
        \end{figure}
    
    To further characterize the modes present in the global simulations, electrostatic heat and particle flux spectra using the global results were computed for the same three radial locations considered in the linear flux tube simulations: $ x/a$ = 0.3, 0.5, and 0.75. These spectra are shown in Figures \ref{fig:localized_flux_spectra_peaked} and \ref{fig:localized_flux_spectra_pedestal}. For Case 1, both the electrostatic heat and particle flux spectra at both $x/a$ = 0.3 and 0.5 peak at the same value $k_y$ = 3.2 cm$^{-1}$, followed by harmonic peaks. The peak mode is the same at the two inner radii, $x/a$ = 0.3 and 0.5, but then shifts to $k_y$ = 2.5 cm$^{-1}$ at $x/a$ = 0.75. Comparatively, at $x/a$ = 0.3, the $Q_{es,e}$ spectrum resulting from the Case 2 profiles has the same peak at $k_y$ = 3.2 cm$^{-1}$ as the Case 1 spectrum at $x/a$ = 0.3, but the Case 2 spectrum has an additional peak at $k_y$ = 1.3 cm$^{-1}$ that is larger in magnitude than the one at $k_y$ = 3.2 cm$^{-1}$. At $x/a$ = 0.5 and 0.75, the same dominant peaks as Case 1 are present in both the heat and particle flux spectra for the spectra resulting from the Case 2 profiles. As expected from the low particle flux at these locations, the two inner radial locations have very small relative peak $\Gamma_{es,e}(k_y)$ magnitudes compared to $x/a$ = 0.75. Regardless of the differences in relative strength of $a/L_n$ and $a/L_T$ between profile sets, the flux spectra at $x/a$ = 0.75 peak at the same $k_y$, $k_y$ = 2.5 cm$^{-1}$. There is a lack of harmonic peaks in the spectra resulting from the Case 2 profiles. The different spectral characteristics of the heat and particle fluxes at $x/a = 0.3$ and $0.5$ for Case 2 show that the contributions of the $k_y$ modes differ in the core. In contrast, farther out at $x/a = 0.75$, the dominant spectral peaks are the same for both heat and particle flux, where $a/L_n$ and $a/L_T$ are of similar magnitude in Case 2. These differences suggest that for Case 1, heat and particle flux are driven by the same modes at all three radial locations, whereas that is only true at $x/a$ = 0.75 for the Case 2 profiles, and at $x/a$ = 0.5 and 0.3, different modes dominate heat transport than particle transport.

    Further, the heat and particle flux spectra in Case 2 are peaked in a narrow range of $k_y$ values with no harmonics, particularly at $x/a$ = 0.5 and 0.75, which is typical for $\nabla n$-driven TEMs \cite{Ernst2009}, despite $a/L_n > a/L_T$ only being true at $x/a$ = 0.75. This suggests that although $a/L_n$ is dominant in a small local region, the turbulence is nonetheless affected globally by the presence of this gradient. This conclusion is supported by considering the dispersion relations in Figure \ref{fig:pl_dispersion}, where there is a distinct difference between the growth rates of the flux tubes at $x/a$ = 0.5 and 0.75, with the former having much higher wavenumbers being linearly unstable in the local limit.

        \begin{figure}[htp!]
            \includegraphics[width=0.7\linewidth]{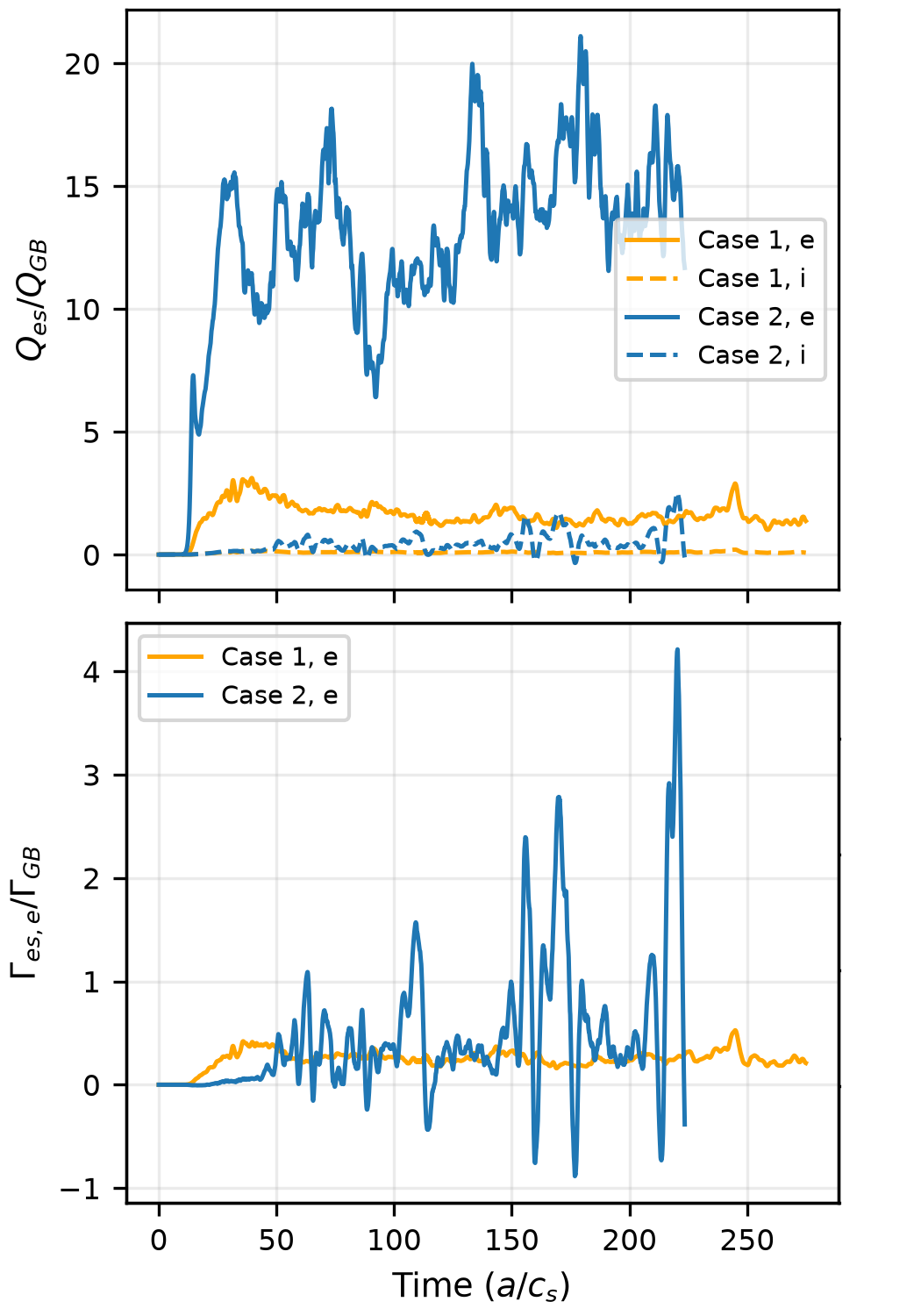}
            \caption{Time traces for the electrostatic heat ($Q_{es,e/i}$, \textit{top}) and particle ($\Gamma_{es,e}$, \textit{bottom}) flux for both electrons (\textit{solid lines}) and ions (\textit{dashed lines}). Intermittent bursts in the particle flux for Case 2 (\textit{blue lines}) are not accompanied by corresponding bursts in their heat flux. Case 1 (\textit{orange lines}) shows more closely correlated heat and particle fluxes. The quasi-stationary state is evident at later times, and averages are taken after $t=150~a/c_s$.}
            \label{fig:time_traces}
        \end{figure}    
    
    Another distinct feature between these two profile sets is the intermittent behavior, as shown in the time traces in Figure \ref{fig:time_traces}. The Case 2 profiles exhibit intermittent particle transport, with large transient spikes in $\Gamma_{es,e}$ during the quasi-stationary state. The same spikes in the particle flux are not seen in the heat flux. This can also be seen in the large width of the shaded bands in Figure \ref{fig:flux_profiles_combined_es}, which represent the standard deviation between binned time averages, where wider bands correspond to larger fluctuations in time around the mean. Additionally, the heat and particle fluxes are strongly correlated in time for Case 1, but for the Case 2 profiles, they are not.
        \begin{figure}[htp!]
            \includegraphics[width=0.7\linewidth]{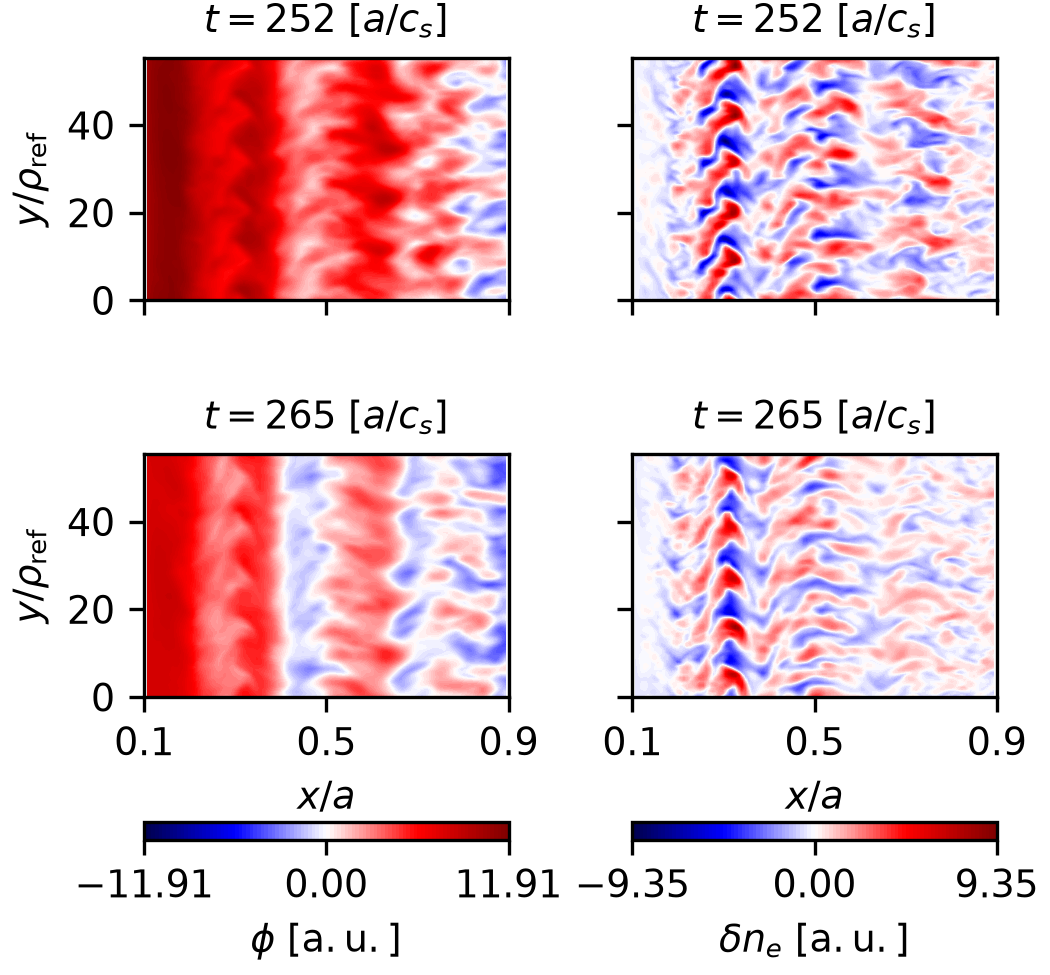}
            \caption{Electrostatic potential contours ($\phi$, \textit{left}) and density fluctuations ($\delta n_e$, \textit{right}) for Case 1 at two times---$t$ = 252.0 $a/c_s$ (\textit{top}) and $t$ = 265.0 $a/c_s$ (\textit{bottom}).}
            \label{fig:peaked_contours}
        \end{figure}
        
         \begin{figure}[htp!]
            \includegraphics[width=0.7\linewidth]{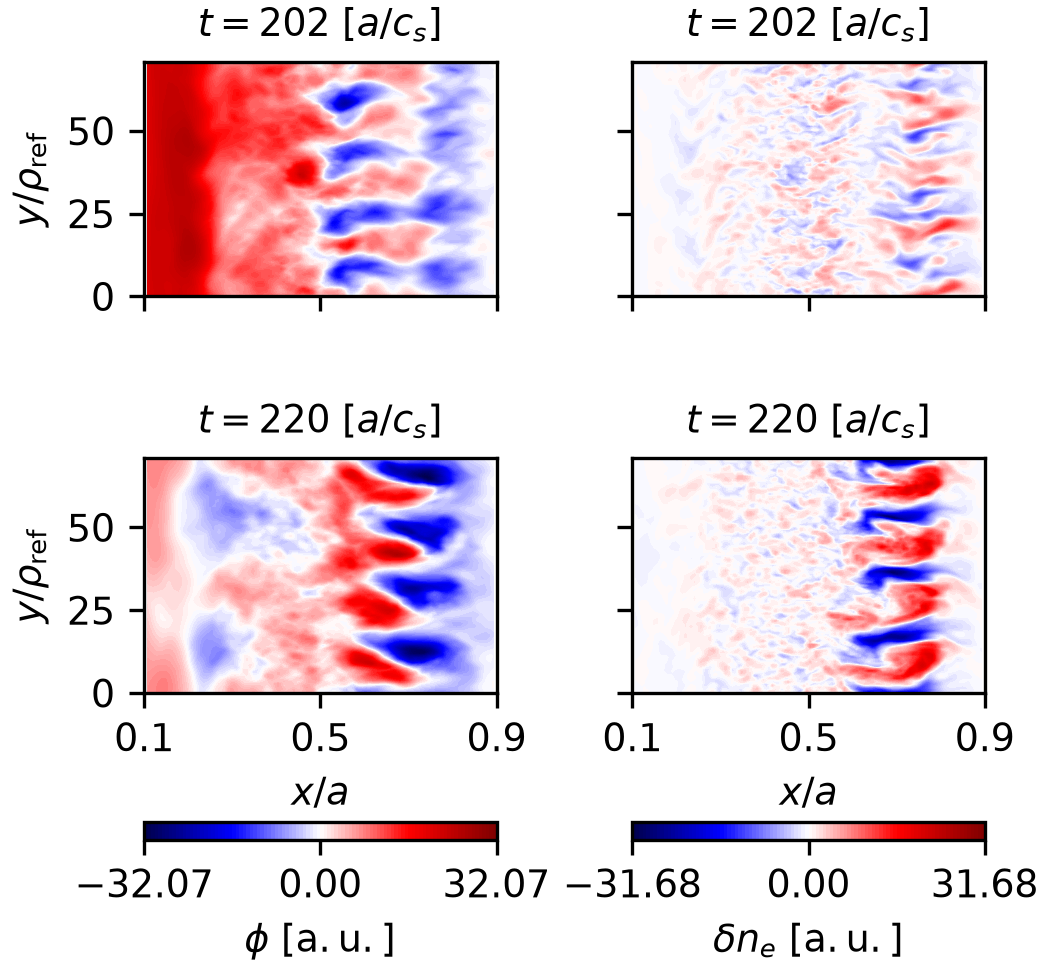}
            \caption{Electrostatic potential contours ($\phi$, \textit{left}) and density fluctuations ($\delta n_e$, \textit{right}) for the Case 2 profiles at two times---$t$ = 202.0 $a/c_s$ (\textit{top}) and $t$ = 220.0 $a/c_s$ (\textit{bottom}).}
            \label{fig:pedestal_contours}
        \end{figure}

    The contours of the electrostatic potential and density are shown in Figure \ref{fig:peaked_contours} for Case 1 and Figure \ref{fig:pedestal_contours} for Case 2, where the different axes in $y/\rho_\text{ref}$ are due to different normalizations $\rho_\text{ref}$. These contours show a mode in the electrostatic potential at $t$ = 202 $a/c_s$ which peaks at $x/a$ = 0.6. Initially, the density fluctuations have finer scale fluctuations in $k_y$ at $x/a$ = 0.75, but as the particle flux peaks a structure of the same $k_y$ then forms in the density fluctuations at later times. This density fluctuation structure is at a different radial position than the initial mode seen in the electrostatic potential, suggesting that this is a global effect.
    
\begin{figure}[htp!]
            \includegraphics[width=0.7\linewidth]{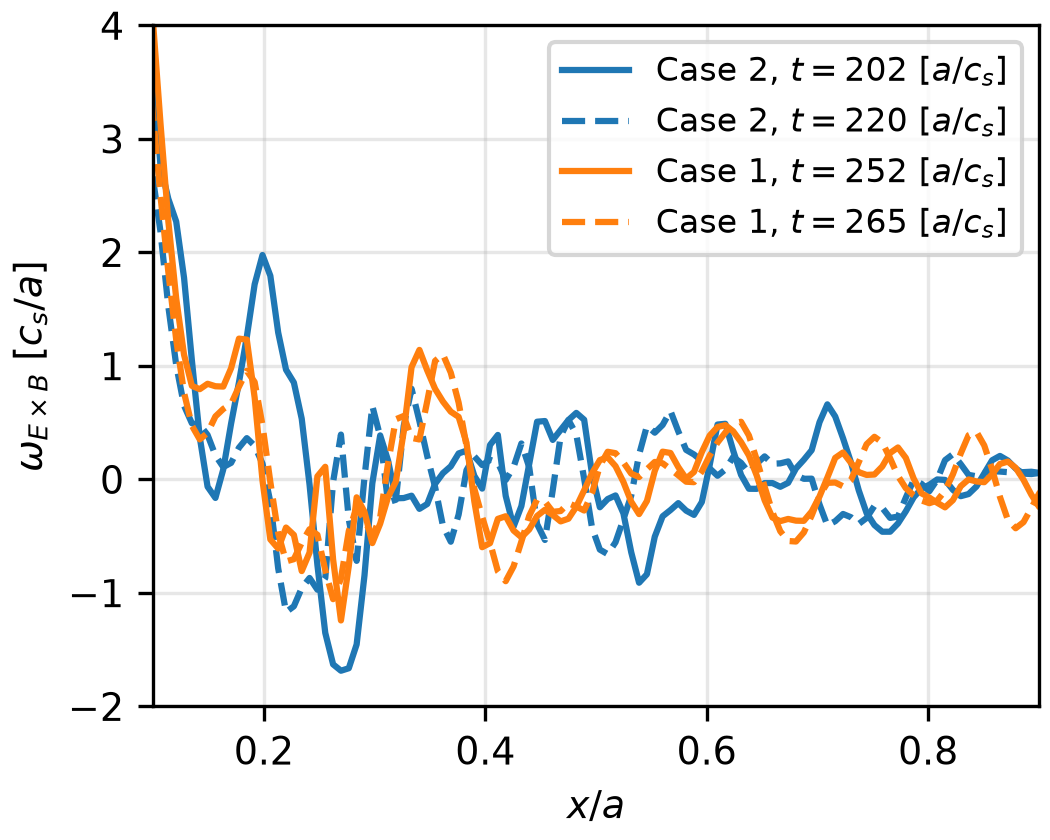}
            \caption{Radial profiles of the shearing rate, $\omega_{E \times B}=d^2 \langle \phi \rangle_{FS}/dx^2$. These times represent temporal minima and maxima of $\omega_{E\times B}$ in each profile case.}
            \label{fig:zf_metrics}
        \end{figure}

    Both simulations contain zonal flows, as seen in the $\phi$ contours for $x/a$ $<$ 0.3, but no clear zonal density structures are evident. Zonal flows are one potential nonlinear saturation mechanism. They have been associated with a reduction in ITG transport in quasi-helically symmetric (QH) and quasi-isodynamic (QI) stellarators \cite{Chen2025}, but have not been found to be a dominant saturation mechanism for collisionless TEMs in gyrokinetic simulations of tokamaks \cite{Chen2022, Singh2023}. The E$\times$B shearing rate is one metric for the importance of zonal flows in turbulence saturation \cite{Hahm1999}. Here, the shearing rate is given by $\omega_{E \times B}=d^2 \langle \phi \rangle_{FS}/dx^2$. Figure \ref{fig:zf_metrics} shows the $\omega_{E \times B}$ radial profile at the same times as the $\phi$ and $n$ contours in Figures \ref{fig:pedestal_contours} and \ref{fig:peaked_contours}. The times shown represent when the shearing rate is at a maximum or a minimum within the quasi-stationary state. The maximum of the shearing rate remains below the threshold for which it is expected to contribute to saturation, $10\gamma_{\mathrm{linear,max}}$ \cite{Hahm1999}, and so the effect of shearing on saturation is likely minimal, but using shearing rate as a metric for the impact of zonal flows does not account for other ways that zonal flows can affect saturation. 
    Previous nonlinear flux tube simulations of HSX found that artificially removing zonal flows led to a substantial increase in turbulent flux despite the simulations that contained zonal flows having weak shearing rates \cite{Faber2015}.
    Additionally, zonal flows can reduce turbulence through nonlinear energy transfer even when shearing rates are low \cite{Terry2000, Makwana2012}, so it is possible that the zonal flows are significant for saturation, even with low shearing rates.

        \begin{figure}
            \centering
            \includegraphics[width=1\linewidth]{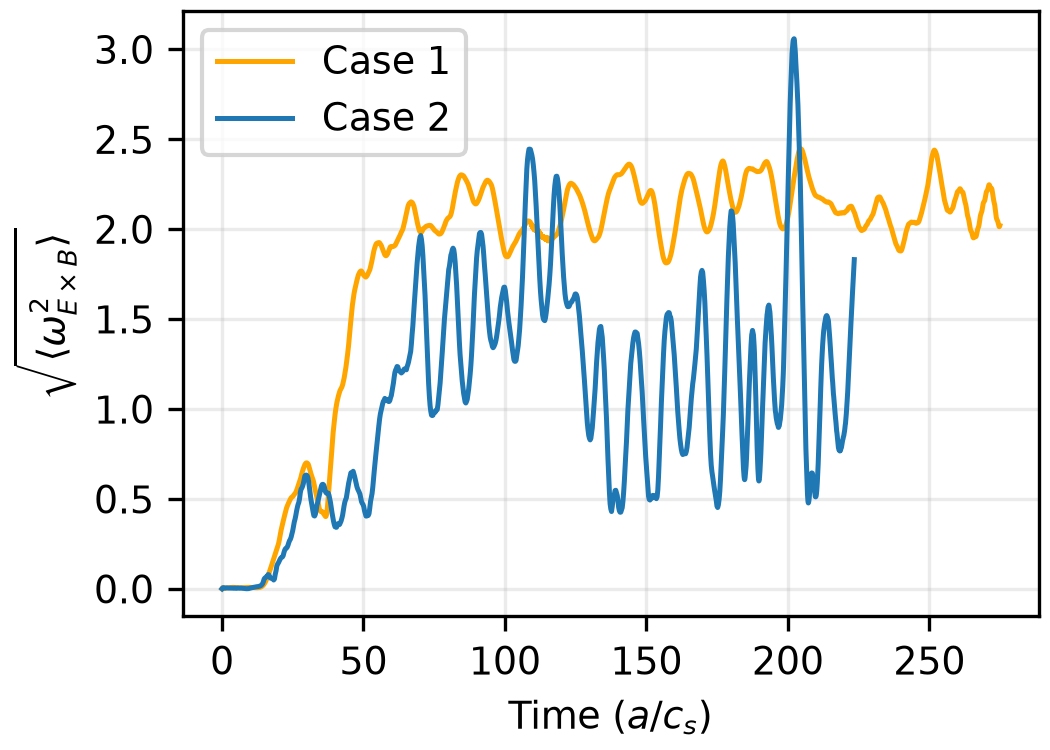}
            \caption{The volume-averaged shearing rate, $\omega_{E \times B}=d^2 \langle \phi \rangle_{FS}/dx^2$, vs time for both Case 1 (\textit{orange}) and Case 2 (\textit{blue}) profiles, showing the bursts in $\omega_{E\times B}$ that are present in the Case 2 profile case but not Case 1.}
            \label{fig:shearing_v_time}
        \end{figure}
        
    Both shearing rates vary radially, but only the shearing rate for Case 2 varies significantly in time, with a transient peak at $x/a$ = 0.2. For Case 2, the shearing rates are higher at the inner radii, rather than near where either the heat or particle flux is significant, so the strongest $E\times B$ shear is radially separated from the regions carrying most of the transport. The peak shearing rates in the region of strongest $E\times B$ shear are still lower than the threshold to be expected to impact saturation. On the other hand, peaks in $\omega_{E \times B}$ precede the transient bursts in $\Gamma_{es,e}$ and the zonal flow structure forms when $\Gamma_{es,e}$ is at a minimum. Then, as shown in Figure \ref{fig:shearing_v_time}, $\omega_{E \times B}$ remains low when $\Gamma_{es,e}$ is high, suggesting there is some relationship between the particle flux and shearing rates for the Case 2 profiles. This type of intermittency between unstable modes and the zonal mode is seen in ITG and $\nabla n$-driven TEM turbulence, where it is consistent with limit cycle oscillations where even relatively weak zonal flows---which may not be strong enough for shearing to suppress turbulence---can facilitate energy transfer to stable modes \cite{Li2021, Li2023, Li2024}. This supports the existence of a $\nabla n$-driven mode existing in this outer region of the simulation domain for Case 2, near $x/a$ = 0.75.
    This time-varying behavior is not seen in Case 1, but the radial peaks in the shearing rate align with the reduction in particle flux near $x/a$ = 0.4, though $\omega_{E \times B}$ is still small here and this is in the region where $a/L_T$ is at a minimum. The appearance of the zonal flow in Case 1 also coincides with the saturation of the heat and particle fluxes, consistent with observations in flux tube simulations of $\nabla n$ TEMs in HSX \cite{Faber2015}.
 
\section{Conclusions}\label{sec:conclusions}
    This work presents a global nonlinear gyrokinetic study of turbulence using the \textsc{Gene-3D} code based on two experimentally motivated profiles from the quasi-helically symmetric stellarator HSX. The parameters of HSX motivate the use of global profiles, rather than the local flux tube domain, because the flux tube approximation assumes the gyroradius is small compared to the machine size, $1/ \rho^* = a / \rho \gg1$. The global nonlinear simulations allow the radial distribution and time evolution of heat and particle transport to be compared across the two profile sets, Case 1 which has a peaked density profile and Case 2 which has a flat-topped density profile, both with peaked temperature profiles. In addition to nonlinear global simulations, linear flux tube and global simulations were also performed.
    
    The linear global simulations show a 35\% higher global growth rate than all growth rates predicted by flux tube simulations. Although the flux tube assumption is often not satisfied in HSX because $1 / \rho^*$ is small, previous flux tube studies have found some agreement with experimental measurements \cite{Singh2024, Smoniewski2025}. Importantly, the comparison between global and local simulations in this work shows that there indeed exist global effects not present in the local simulations. However, the extent to which global effects impact overall transport in HSX remains to be further studied.
    
    In the global nonlinear simulations, the predicted saturated electrostatic electron heat and particle fluxes are higher for Case 2, but the difference is much larger for heat transport. The radially averaged electron heat flux is nearly an order of magnitude higher in Case 2, whereas the particle flux is only \~60\% higher for Case 2 compared to Case 1, so the change in localization of gradients affects heat and particle transport differently, rather than producing a comparable change in both. The transport is predominantly electrostatic in both cases. The low ion temperatures and small wavenumbers contributing to the nonlinear electron fluxes are consistent with TEM transport. Further, the ratio $\eta_e = (a/L_T)/(a/L_n)$ suggests $\nabla T$-driven transport is dominant for most of the radial domain in both cases, with $\eta_e <$ 1 only at the edge of the radial domain in Case 2. This low value of $\eta_e$ outside of $x/a$ = 0.6 in Case 2 suggests $\nabla n$-driven transport is dominant locally in this region, thus having both $\nabla T$ and $\nabla n$ dominated transport in the same plasma as a result of profile shaping. The gradient that is non-dominant by magnitude, $a/L_n$ in this case, does seem to impact the global turbulence, though. Despite $a/L_n$ peaking above $a/L_T$ in one narrow region of the Case 2 profiles, flux spectra at both $x/a$ = 0.5 and 0.75 show characteristics of $\nabla n$-driven turbulence, with narrow spectra consistent with a reduced cascade. 
    
    In Case 1 heat and particle transport are radially and temporally correlated. In Case 2 the heat and particle transport are separate, with different radial peaks and temporal evolution. The difference between the transport channels--heat and particle flux--is also seen in the flux spectra. Case 1 has harmonic spectral peaks and corresponding dominant $k_y$ peaks in heat and particle flux, together with closely correlated heat and particle fluxes in time. The Case 2 profiles lack the same harmonic structure and exhibit differences between the heat and particle flux spectra at the inner radii. Their particle flux also exhibits intermittent bursts without corresponding heat-flux bursts. This intermittent behavior is another factor that ties this particle flux to $\nabla n$-driven TEMs. 
    
    Zonal flows are present in both simulations, and their radial structure and temporal evolution correspond with features of the fluxes. For Case 2, particle-flux bursts follow peaks in the shearing rate, although the strongest shear occurs at inner radii while the particle flux is localized farther outward. Case 1 lacks these bursts and has a shearing rate that varies less significantly in time. The heat flux peak in Case 1 is bracketed by peaks in shear, and the reduction in particle flux near $x/a=0.4$ coincides with a radial peak in the shearing rate. These relationships suggest that zonal flows may influence the transport despite low shearing rates, but the analysis performed here does not measure nonlinear energy transfer through three-wave interactions, and further work is needed to determine the role of zonal flows in saturation. Zonal flows are also thought to be more important for the saturation of $\nabla n$-driven TEMs than when $\eta_e > 1$ \cite{Ernst2009}. Prior work has been done to study $\nabla n$-driven TEM turbulence in HSX, in addition to the current evidence of $\nabla T$-driven TEM turbulence. These results then motivate further study of zonal flows for varying profiles in HSX, which could provide understanding of the differences of $\nabla T$- and $\nabla n$-driven TEMs and how they saturate as these remain open questions in the study of TEM turbulence.
    
\begin{acknowledgments}
    This work was supported by the U.S. Department of Energy, Office of Science, Office of Fusion Energy Sciences, Award No. DE-FG02-93ER54222. This research used resources of the National Energy Research Scientific Computing Center (NERSC), a Department of Energy User Facility using NERSC FES-ERCAP 0036453.
\end{acknowledgments}

\section*{Data Availability Statement}
The data that support the findings of this study are available from the corresponding author upon reasonable request.

\appendix
    \section{Ion profiles} \label{sec:ions}
\begin{figure}[htp!]
            \begin{subfigure}{\linewidth}
                \includegraphics[width=0.7\linewidth]{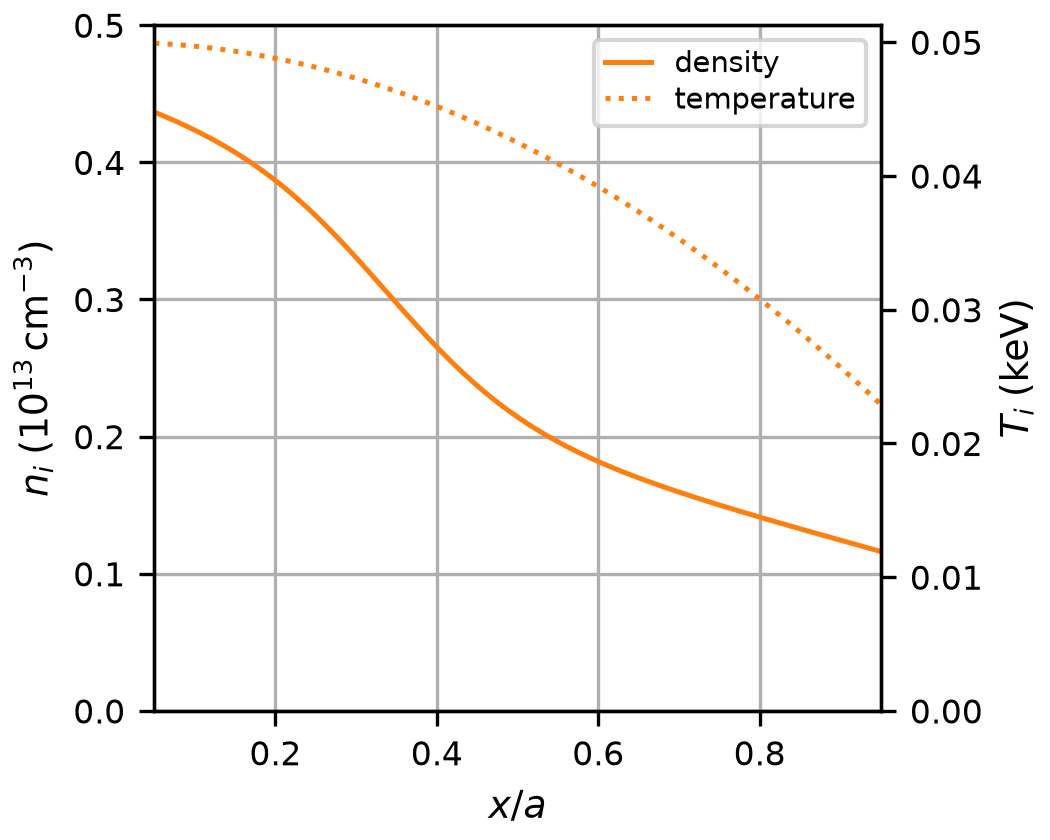}
            \end{subfigure}
            \hfill
            \begin{subfigure}{\linewidth}
                \includegraphics[width=0.7\linewidth]{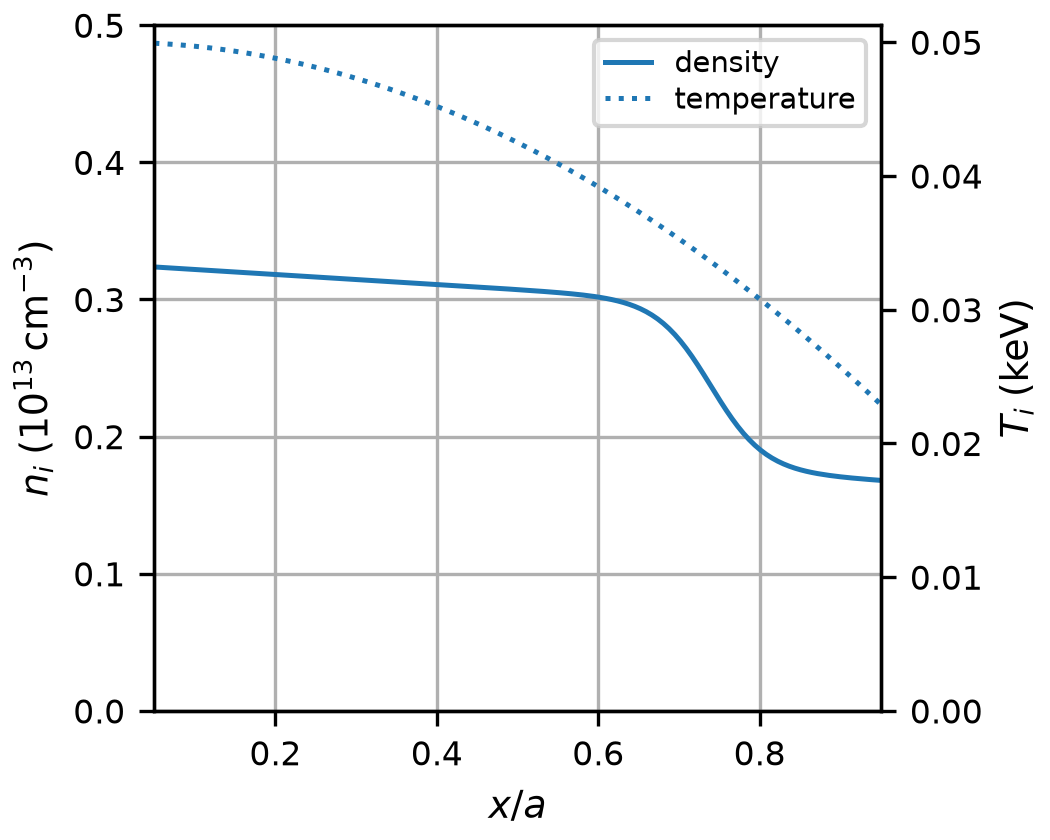}
            \end{subfigure}
            \caption{Ion temperature ($T_i$, \textit{dotted lines}) and density ($n_i$, \textit{solid lines}) profiles for Case 1 (\textit{top, orange}) and Case 2 (\textit{bottom, blue}), with radial position ($x$) normalized to the effective minor radius, $a$.}
            \label{fig:ion_profiles}
        \end{figure}

    The ion profiles used for both simulations, Case 1 and Case 2, are shown in Figure \ref{fig:ion_profiles}.
    
\bibliography{references}

@article{Adam1976,
  title = {Destabilization of the Trapped-Electron Mode by Magnetic Curvature Drift Resonances},
  author = {Adam, J. C. and Tang, W. M. and Rutherford, P. H.},
  year = 1976,
  month = apr,
  journal = {Phys. Fluids},
  volume = {19},
  number = {4},
  pages = {561--566},
  issn = {0031-9171},
  doi = {10.1063/1.861489},
  urldate = {2026-05-28},
  langid = {english}
}

@article{Anderson1995,
  title = {The {{Helically Symmetric Experiment}}, ({{HSX}}) {{Goals}}, {{Design}} and {{Status}}},
  author = {Anderson, F. Simon B. and Almagri, Abdulgader F. and Anderson, David T. and Matthews, Peter G. and Talmadge, Joseph N. and Shohet, J. Leon},
  year = 1995,
  month = apr,
  journal = {Fusion Technol.},
  volume = {27},
  number = {3T},
  pages = {273--277},
  issn = {0748-1896},
  doi = {10.13182/FST95-A11947086},
  urldate = {2026-01-08},
  langid = {english}
}

@article{Beer1995,
  title = {Field-Aligned Coordinates for Nonlinear Simulatisns of Tokamak Turbulence},
  author = {Beer, M A and Cowley, S C},
  year = 1995,
  month = mar,
  journal = {Phys. Plasmas},
  volume = {2},
  number = {7},
  pages = {2687--2700},
  doi = {10.1063/1.871232},
  langid = {english}
}

@article{Beidler1990,
  title = {Physics and {{Engineering Design}} for {{Wendelstein VII-X}}},
  author = {Beidler, Craig and Grieger, G{\"u}nter and Herrnegger, Franz and Harmeyer, Ewald and Kisslinger, Johann and Lotz, Wolf and Maassberg, Henning and Merkel, Peter and N{\"u}hrenberg, J{\"u}rgen and Rau, Fritz and Sapper, J{\"o}rg and Sardei, Francesco and Scardovelli, Ruben and Schl{\"u}ter, Arnulf and Wobig, Horst},
  year = 1990,
  month = jan,
  journal = {Fusion Technol.},
  volume = {17},
  number = {1},
  pages = {148--168},
  issn = {0748-1896},
  doi = {10.13182/FST90-A29178},
  urldate = {2026-09-20},
  langid = {english}
}

@article{Beidler2021,
  title = {Demonstration of Reduced Neoclassical Energy Transport in {{Wendelstein}} 7-{{X}}},
  author = {Beidler, C. D. and Smith, H. M. and Alonso, A. and Andreeva, T. and Baldzuhn, J. and Beurskens, M. N. A. and Borchardt, M. and Bozhenkov, S. A. and Brunner, K. J. and Damm, H. and Drevlak, M. and Ford, O. P. and Fuchert, G. and Geiger, J. and Helander, P. and Hergenhahn, U. and Hirsch, M. and H{\"o}fel, U. and Kazakov, {\relax Ye}. O. and Kleiber, R. and Krychowiak, M. and Kwak, S. and Langenberg, A. and Laqua, H. P. and Neuner, U. and Pablant, N. A. and Pasch, E. and Pavone, A. and Pedersen, T. S. and Rahbarnia, K. and Schilling, J. and Scott, E. R. and Stange, T. and Svensson, J. and Thomsen, H. and Turkin, Y. and Warmer, F. and Wolf, R. C. and Zhang, D. and {the W7-X Team} and Abramovic, I. and {\"A}k{\"a}slompolo, S. and Alcus{\'o}n, J. and Aleynikov, P. and Aleynikova, K. and Ali, A. and Alonso, A. and Anda, G. and Ascasibar, E. and B{\"a}hner, J. P. and Baek, S. G. and Balden, M. and Banduch, M. and Barbui, T. and Behr, W. and Benndorf, A. and Biedermann, C. and Biel, W. and Blackwell, B. and Blanco, E. and Blatzheim, M. and Ballinger, S. and Bluhm, T. and B{\"o}ckenhoff, D. and B{\"o}swirth, B. and B{\"o}ttger, L.-G. and Borsuk, V. and Boscary, J. and Bosch, H.-S. and Brakel, R. and Brand, H. and Brandt, C. and Br{\"a}uer, T. and Braune, H. and Brezinsek, S. and Brunner, K.-J. and Burhenn, R. and Bussiahn, R. and Buttensch{\"o}n, B. and Bykov, V. and Cai, J. and Calvo, I. and Cannas, B. and Cappa, A. and Carls, A. and Carraro, L. and Carvalho, B. and Castejon, F. and Charl, A. and Chaudhary, N. and Chauvin, D. and Chernyshev, F. and Cianciosa, M. and Citarella, R. and Claps, G. and Coenen, J. and Cole, M. and Cole, M. J. and Cordella, F. and Cseh, G. and Czarnecka, A. and Czerski, K. and Czerwinski, M. and Czymek, G. and Da Molin, A. and Da Silva, A. and De La Pena, A. and Degenkolbe, S. and Dhard, C. P. and Dibon, M. and Dinklage, A. and Dittmar, T. and Drewelow, P. and Drews, P. and Durodie, F. and Edlund, E. and Effenberg, F. and Ehrke, G. and Elgeti, S. and Endler, M. and Ennis, D. and Esteban, H. and Estrada, T. and Fellinger, J. and Feng, Y. and Flom, E. and Fernandes, H. and Fietz, W. H. and Figacz, W. and Fontdecaba, J. and Fornal, T. and Frerichs, H. and Freund, A. and Funaba, T. and Galkowski, A. and Gantenbein, G. and Gao, Y. and Garc{\'i}a Rega{\~n}a, J. and Gates, D. and Geiger, B. and Giannella, V. and Gogoleva, A. and Goncalves, B. and Goriaev, A. and Gradic, D. and Grahl, M. and Green, J. and Greuner, H. and Grosman, A. and Grote, H. and Gruca, M. and Grulke, O. and Guerard, C. and Hacker, P. and Han, X. and Harris, J. H. and Hartmann, D. and Hathiramani, D. and Hein, B. and Heinemann, B. and Helander, P. and Henneberg, S. and Henkel, M. and Hergenhahn, U. and Hernandez Sanchez, J. and Hidalgo, C. and Hollfeld, K. P. and H{\"o}lting, A. and H{\"o}schen, D. and Houry, M. and Howard, J. and Huang, X. and Huang, Z. and Hubeny, M. and Huber, M. and Hunger, H. and Ida, K. and Ilkei, T. and Illy, S. and Israeli, B. and Jablonski, S. and Jakubowski, M. and Jelonnek, J. and Jenzsch, H. and Jesche, T. and Jia, M. and Junghanns, P. and Kacmarczyk, J. and Kallmeyer, J.-P. and Kamionka, U. and Kasahara, H. and Kasparek, W. and Kenmochi, N. and Killer, C. and Kirschner, A. and Klinger, T. and Knauer, J. and Knaup, M. and Knieps, A. and Kobarg, T. and Kocsis, G. and K{\"o}chl, F. and Kolesnichenko, Y. and K{\"o}nies, A. and K{\"o}nig, R. and Kornejew, P. and Koschinsky, J.-P. and K{\"o}ster, F. and Kr{\"a}mer, M. and Krampitz, R. and {Kr{\"a}mer-Flecken}, A. and Krawczyk, N. and Kremeyer, T. and Krom, J. and Ksiazek, I. and Kubkowska, M. and K{\"u}hner, G. and {Kurki-Suonio}, T. and Kurz, P. A. and Landreman, M. and Lang, P. and Lang, R. and Langish, S. and Laqua, H. and Laube, R. and Lazerson, S. and Lechte, C. and Lennartz, M. and Leonhardt, W. and Li, C. and Li, C. and Li, Y. and Liang, Y. and Linsmeier, C. and Liu, S. and Lobsien, J.-F. and Loesser, D. and Loizu Cisquella, J. and Lore, J. and Lorenz, A. and Losert, M. and L{\"u}cke, A. and Lumsdaine, A. and Lutsenko, V. and Maa{\ss}berg, H. and Marchuk, O. and Matthew, J. H. and Marsen, S. and Marushchenko, M. and Masuzaki, S. and Maurer, D. and Mayer, M. and McCarthy, K. and McNeely, P. and Meier, A. and Mellein, D. and Mendelevitch, B. and Mertens, P. and Mikkelsen, D. and Mishchenko, A. and Missal, B. and Mittelstaedt, J. and Mizuuchi, T. and Mollen, A. and Moncada, V. and M{\"o}nnich, T. and Morisaki, T. and Moseev, D. and Murakami, S. and N{\'a}fr{\'a}di, G. and Nagel, M. and Naujoks, D. and Neilson, H. and Neu, R. and Neubauer, O. and Ngo, T. and Nicolai, D. and Nielsen, S. K. and Niemann, H. and Nishizawa, T. and Nocentini, R. and N{\"u}hrenberg, C. and N{\"u}hrenberg, J. and Obermayer, S. and Offermanns, G. and Ogawa, K. and {\"O}lmanns, J. and Ongena, J. and Oosterbeek, J. W. and Orozco, G. and Otte, M. and Pacios Rodriguez, L. and Panadero, N. and Panadero Alvarez, N. and Papenfu{\ss}, D. and Paqay, S. and Pawelec, E. and Pedersen, T. S. and Pelka, G. and Perseo, V. and Peterson, B. and Pilopp, D. and Pingel, S. and Pisano, F. and Plaum, B. and Plunk, G. and P{\"o}l{\"o}skei, P. and Porkolab, M. and Proll, J. and Puiatti, M.-E. and Puig Sitjes, A. and Purps, F. and Rack, M. and R{\'e}csei, S. and Reiman, A. and Reimold, F. and Reiter, D. and Remppel, F. and Renard, S. and Riedl, R. and Riemann, J. and Risse, K. and Rohde, V. and R{\"o}hlinger, H. and Rom{\'e}, M. and Rondeshagen, D. and Rong, P. and Roth, B. and Rudischhauser, L. and Rummel, K. and Rummel, T. and Runov, A. and Rust, N. and Ryc, L. and Ryosuke, S. and Sakamoto, R. and Salewski, M. and Samartsev, A. and S{\'a}nchez, E. and Sano, F. and Satake, S. and Schacht, J. and Satheeswaran, G. and Schauer, F. and Scherer, T. and Schlaich, A. and Schlisio, G. and Schluck, F. and Schl{\"u}ter, K.-H. and Schmitt, J. and Schmitz, H. and Schmitz, O. and Schmuck, S. and Schneider, M. and Schneider, W. and Scholz, P. and Schrittwieser, R. and Schr{\"o}der, M. and Schr{\"o}der, T. and Schroeder, R. and Schumacher, H. and Schweer, B. and Sereda, S. and Shanahan, B. and Sibilia, M. and Sinha, P. and Sipli{\"a}, S. and Slaby, C. and Sleczka, M. and Spiess, W. and Spong, D. A. and Spring, A. and Stadler, R. and Stejner, M. and Stephey, L. and Stridde, U. and Suzuki, C. and Szab{\'o}, V. and Szabolics, T. and Szepesi, T. and {Sz{\"o}kefalvi-Nagy}, Z. and Tamura, N. and Tancetti, A. and Terry, J. and Thomas, J. and Thumm, M. and Travere, J. M. and Traverso, P. and Tretter, J. and Trimino Mora, H. and Tsuchiya, H. and Tsujimura, T. and Tulip{\'a}n, S. and Unterberg, B. and Vakulchyk, I. and Valet, S. and Van{\'o}, L. and Van Eeten, P. and Van Milligen, B. and Van Vuuren, A. J. and Vela, L. and Velasco, J.-L. and Vergote, M. and Vervier, M. and Vianello, N. and Viebke, H. and Vilbrandt, R. and Von Stechow, A. and Vork{\"o}per, A. and Wadle, S. and Wagner, F. and Wang, E. and Wang, N. and Wang, Z. and Wauters, T. and Wegener, L. and Weggen, J. and Wegner, T. and Wei, Y. and Weir, G. and Wendorf, J. and Wenzel, U. and Werner, A. and White, A. and Wiegel, B. and Wilde, F. and Windisch, T. and Winkler, M. and Winter, A. and Winters, V. and Wolf, S. and Wolf, R. C. and Wright, A. and Wurden, G. and Xanthopoulos, P. and Yamada, H. and Yamada, I. and Yasuhara, R. and Yokoyama, M. and Zanini, M. and Zarnstorff, M. and Zeitler, A. and Zhang, H. and Zhu, J. and Zilker, M. and Zocco, A. and Zoletnik, S. and Zuin, M.},
  year = 2021,
  month = aug,
  journal = {Nature},
  volume = {596},
  number = {7871},
  pages = {221--226},
  issn = {0028-0836, 1476-4687},
  doi = {10.1038/s41586-021-03687-w},
  urldate = {2026-05-26},
  langid = {english}
}

@article{Canik2007,
  title = {Reduced Particle and Heat Transport with Quasisymmetry in the {{Helically Symmetric Experiment}}},
  author = {Canik, J. M. and Anderson, D. T. and Anderson, F. S. B. and Clark, C. and Likin, K. M. and Talmadge, J. N. and Zhai, K.},
  year = 2007,
  month = may,
  journal = {Phys. Plasmas},
  volume = {14},
  number = {5},
  pages = {056107},
  issn = {1070-664X, 1089-7674},
  doi = {10.1063/1.2709862},
  urldate = {2025-12-30},
  langid = {english}
}

@article{Casati2008,
  title = {Temperature Ratio Dependence of Ion Temperature Gradient and Trapped Electron Mode Instability Thresholds},
  author = {Casati, Alessandro and Bourdelle, C. and Garbet, X. and Imbeaux, F.},
  year = 2008,
  month = apr,
  journal = {Phys. Plasmas},
  volume = {15},
  number = {4},
  pages = {042310},
  issn = {1070-664X, 1089-7674},
  doi = {10.1063/1.2906223},
  urldate = {2026-05-27},
  langid = {english}
}

@article{Chen2022,
  title = {How {{Zonal Flow Affects Trapped-Electron-Driven Turbulence}} in {{Tokamak Plasmas}}},
  author = {Chen, Haotian and Chen, Liu},
  year = 2022,
  month = jan,
  journal = {Phys. Rev. Lett.},
  volume = {128},
  number = {2},
  pages = {025003},
  issn = {0031-9007, 1079-7114},
  doi = {10.1103/PhysRevLett.128.025003},
  urldate = {2026-05-19},
  langid = {english}
}

@article{Chen2025,
  title = {Geometry Effects on Zonal Flow Dynamics and Turbulent Transport in Optimized Stellarators},
  author = {Chen, Haotian and Wei, Xishuo and Zhu, Hongxuan and Lin, Zhihong},
  year = 2025,
  month = jul,
  journal = {Nucl. Fusion},
  volume = {65},
  number = {7},
  pages = {074002},
  issn = {0029-5515, 1741-4326},
  doi = {10.1088/1741-4326/adde6f},
  urldate = {2026-02-19}
}

@article{Ernst2009,
  title = {Role of Zonal Flows in Trapped Electron Mode Turbulence through Nonlinear Gyrokinetic Particle and Continuum Simulation},
  author = {Ernst, D. R. and Lang, J. and Nevins, W. M. and Hoffman, M. and Chen, Y. and Dorland, W. and Parker, S.},
  year = 2009,
  month = may,
  journal = {Phys. Plasmas},
  volume = {16},
  number = {5},
  pages = {055906},
  issn = {1070-664X, 1089-7674},
  doi = {10.1063/1.3116282},
  urldate = {2025-11-24},
  langid = {english}
}

@article{Faber2015,
  title = {Gyrokinetic Studies of Trapped Electron Mode Turbulence in the {{Helically Symmetric eXperiment}} Stellarator},
  author = {Faber, B. J. and Pueschel, M. J. and Proll, J. H. E. and Xanthopoulos, P. and Terry, P. W. and Hegna, C. C. and Weir, G. M. and Likin, K. M. and Talmadge, J. N.},
  year = 2015,
  month = jul,
  journal = {Phys. Plasmas},
  volume = {22},
  number = {7},
  pages = {072305},
  issn = {1070-664X, 1089-7674},
  doi = {10.1063/1.4926510},
  urldate = {2026-02-06},
  langid = {english}
}

@article{Faber2018,
  title = {Stellarator Microinstabilities and Turbulence at Low Magnetic Shear},
  author = {Faber, B.~J. and Pueschel, M.~J. and Terry, P.~W. and Hegna, C.~C. and Roman, J.~E.},
  year = 2018,
  month = oct,
  journal = {J. Plasma Phys.},
  volume = {84},
  number = {5},
  pages = {905840503},
  issn = {0022-3778, 1469-7807},
  doi = {10.1017/S0022377818001022},
  urldate = {2026-04-15},
  copyright = {https://www.cambridge.org/core/terms},
  langid = {english}
}

@article{Gerard2023,
  title = {Optimizing the {{HSX}} Stellarator for Microinstability by Coil-Current Adjustments},
  author = {Gerard, M.J. and Geiger, B. and Pueschel, M.J. and Bader, A. and Hegna, C.C. and Faber, B.J. and Terry, P.W. and Kumar, S.T.A. and Schmitt, J.C.},
  year = 2023,
  month = may,
  journal = {Nucl. Fusion},
  volume = {63},
  number = {5},
  pages = {056004},
  issn = {0029-5515, 1741-4326},
  doi = {10.1088/1741-4326/acc1f6},
  urldate = {2026-05-13}
}

@article{Germaschewski2021,
  title = {Toward Exascale Whole-Device Modeling of Fusion Devices: {{Porting}} the {{GENE}} Gyrokinetic Microturbulence Code to {{GPU}}},
  shorttitle = {Toward Exascale Whole-Device Modeling of Fusion Devices},
  author = {Germaschewski, K. and Allen, B. and Dannert, T. and Hrywniak, M. and Donaghy, J. and Merlo, G. and Ethier, S. and D'Azevedo, E. and Jenko, F. and Bhattacharjee, A.},
  year = 2021,
  month = jun,
  journal = {Phys. Plasmas},
  volume = {28},
  number = {6},
  pages = {062501},
  issn = {1070-664X, 1089-7674},
  doi = {10.1063/5.0046327},
  urldate = {2026-05-13},
  langid = {english}
}

@article{Gorler2011,
  title = {Flux- and Gradient-Driven Global Gyrokinetic Simulation of Tokamak Turbulence},
  author = {G{\"o}rler, Tobias and Lapillonne, Xavier and Brunner, Stephan and Dannert, Tilman and Jenko, Frank and Aghdam, Sohrab Khosh and Marcus, Patrick and McMillan, Ben F. and Merz, Florian and Sauter, Olivier and Told, Daniel and Villard, Laurent},
  year = 2011,
  month = may,
  journal = {Phys. Plasmas},
  volume = {18},
  number = {5},
  pages = {056103},
  issn = {1070-664X, 1089-7674},
  doi = {10.1063/1.3567484},
  urldate = {2026-06-11},
  langid = {english}
}

@article{Grieger1992,
  title = {Physics Optimization of Stellarators},
  author = {Grieger, G. and Lotz, W. and Merkel, P. and N{\"u}hrenberg, J. and Sapper, J. and Strumberger, E. and Wobig, H. and Burhenn, R. and Erckmann, V. and Gasparino, U. and Giannone, L. and Hartfuss, H. J. and Jaenicke, R. and K{\"u}hner, G. and Ringler, H. and Weller, A. and Wagner, F. and {the W7-X Team} and {the W7-AS Team}},
  year = 1992,
  month = jul,
  journal = {Phys. Fluids B Plasma Phys.},
  volume = {4},
  number = {7},
  pages = {2081--2091},
  issn = {0899-8221},
  doi = {10.1063/1.860481},
  urldate = {2026-09-20},
  langid = {english}
}

@article{Hahm1999,
  title = {Shearing Rate of Time-Dependent {{E}}\texttimes{{B}} Flow},
  author = {Hahm, T. S. and Beer, M. A. and Lin, Z. and Hammett, G. W. and Lee, W. W. and Tang, W. M.},
  year = 1999,
  month = mar,
  journal = {Phys. Plasmas},
  volume = {6},
  number = {3},
  pages = {922--926},
  issn = {1070-664X, 1089-7674},
  doi = {10.1063/1.873331},
  urldate = {2026-07-01},
  langid = {english}
}

@article{Hegna2022,
  title = {Improving the Stellarator through Advances in Plasma Theory},
  author = {Hegna, C.C. and Anderson, D.T. and Bader, A. and Bechtel, T.A. and Bhattacharjee, A. and Cole, M. and Drevlak, M. and Duff, J.M. and Faber, B.J. and Hudson, S.R. and Kotschenreuther, M. and Kruger, T.G. and Landreman, M. and McKinney, I.J. and Paul, E. and Pueschel, M.J. and Schmitt, J.S. and Terry, P.W. and Ware, A.S. and Zarnstorff, M. and Zhu, C.},
  year = 2022,
  month = apr,
  journal = {Nucl. Fusion},
  volume = {62},
  number = {4},
  pages = {042012},
  issn = {0029-5515, 1741-4326},
  doi = {10.1088/1741-4326/ac29d0},
  urldate = {2026-05-28}
}

@article{Helander2014,
  title = {Theory of Plasma Confinement in Non-Axisymmetric Magnetic Fields},
  author = {Helander, Per},
  year = 2014,
  month = aug,
  journal = {Rep. Prog. Phys.},
  volume = {77},
  number = {8},
  pages = {087001},
  issn = {0034-4885, 1361-6633},
  doi = {10.1088/0034-4885/77/8/087001},
  urldate = {2026-05-28},
  copyright = {http://iopscience.iop.org/info/page/text-and-data-mining}
}

@article{Hindenlang2026,
  title = {{{GVEC}}: {{A}} Flexible {{3D MHD}} Equilibrium Solver},
  shorttitle = {{{GVEC}}},
  author = {Hindenlang, Florian and Maj, Omar and Babin, Robert and K{\"o}berl, Robert and Muir, Dean and Ribeiro, Tiago Tamissa and Rampp, Markus and Sonnendr{\"u}cker, Eric},
  year = 2026,
  month = apr,
  journal = {J. Open Source Softw.},
  volume = {11},
  number = {120},
  pages = {9670},
  issn = {2475-9066},
  doi = {10.21105/joss.09670},
  urldate = {2026-05-19},
  copyright = {http://creativecommons.org/licenses/by/4.0/}
}

@article{Jenko2000,
  title = {Electron Temperature Gradient Driven Turbulence},
  author = {Jenko, F. and Dorland, W. and Kotschenreuther, M. and Rogers, B. N.},
  year = 2000,
  month = may,
  journal = {Phys. Plasmas},
  volume = {7},
  number = {5},
  pages = {1904--1910},
  issn = {1070-664X, 1089-7674},
  doi = {10.1063/1.874014},
  urldate = {2026-02-23},
  langid = {english}
}

@article{Kadomtsev1971,
  title = {Trapped Particles in Toroidal Magnetic Systems},
  author = {Kadomtsev, B.B. and Pogutse, O.P.},
  year = 1971,
  month = jan,
  journal = {Nucl. Fusion},
  volume = {11},
  number = {1},
  pages = {67--92},
  issn = {0029-5515, 1741-4326},
  doi = {10.1088/0029-5515/11/1/010},
  urldate = {2026-05-28}
}

@article{Krommes2012,
  title = {The {{Gyrokinetic Description}} of {{Microturbulence}} in {{Magnetized Plasmas}}},
  author = {Krommes, John A.},
  year = 2012,
  month = jan,
  journal = {Annu. Rev. Fluid Mech.},
  volume = {44},
  number = {1},
  pages = {175--201},
  issn = {0066-4189, 1545-4479},
  doi = {10.1146/annurev-fluid-120710-101223},
  urldate = {2026-05-28},
  langid = {english}
}

@article{Lang2007,
  title = {Gyrokinetic {$\delta$}f Particle Simulation of Trapped Electron Mode Driven Turbulence},
  author = {Lang, Jianying and Chen, Yang and Parker, Scott E.},
  year = 2007,
  month = aug,
  journal = {Phys. Plasmas},
  volume = {14},
  number = {8},
  pages = {082315},
  issn = {1070-664X, 1089-7674},
  doi = {10.1063/1.2771141},
  urldate = {2026-05-28},
  langid = {english}
}

@article{Li2016,
  title = {Canonical Straight Field Line Magnetic Flux Coordinates for Tokamaks},
  author = {Li, Meng and Breizman, Boris N. and Zheng, Linjin},
  year = 2016,
  month = dec,
  journal = {J. Comput. Phys.},
  volume = {326},
  pages = {334--341},
  issn = {00219991},
  doi = {10.1016/j.jcp.2016.09.004},
  urldate = {2026-05-13},
  langid = {english}
}

@article{Li2021,
  title = {Saturation Physics of Threshold Heat-Flux Reduction},
  author = {Li, P.-Y. and Terry, P. W. and Whelan, G. G. and Pueschel, M. J.},
  year = 2021,
  month = oct,
  journal = {Phys. Plasmas},
  volume = {28},
  number = {10},
  pages = {102507},
  issn = {1070-664X, 1089-7674},
  doi = {10.1063/5.0059335},
  urldate = {2026-10-15},
  langid = {english}
}

@article{Li2023,
  title = {On the Role of Mode Resonances in Regulating Zonal-Flow-Moderated Plasma Microturbulence},
  author = {Li, P.-Y. and Pueschel, M.J. and Terry, P.W. and Whelan, G.G.},
  year = 2023,
  month = feb,
  journal = {Nucl. Fusion},
  volume = {63},
  number = {2},
  pages = {026028},
  issn = {0029-5515, 1741-4326},
  doi = {10.1088/1741-4326/acae37},
  urldate = {2026-10-15}
}

@article{Li2024,
  title = {Limit Cycle Oscillations in the Zonal-Flow-Catalyzed Interactions of Ion-Temperature-Gradient Turbulence},
  author = {Li, P.-Y. and Terry, P. W.},
  year = 2024,
  month = oct,
  journal = {Phys. Plasmas},
  volume = {31},
  number = {10},
  pages = {102304},
  issn = {1070-664X, 1089-7674},
  doi = {10.1063/5.0226794},
  urldate = {2026-10-15},
  langid = {english}
}

@article{Makwana2012,
  title = {Role of Stable Modes in Zonal Flow Regulated Turbulence},
  author = {Makwana, K. D. and Terry, P. W. and Kim, J.-H.},
  year = 2012,
  month = jun,
  journal = {Phys. Plasmas},
  volume = {19},
  number = {6},
  pages = {062310},
  issn = {1070-664X, 1089-7674},
  doi = {10.1063/1.4729906},
  urldate = {2026-05-19},
  langid = {english}
}

@article{Maurer2020,
  title = {{{GENE-3D}}: {{A}} Global Gyrokinetic Turbulence Code for Stellarators},
  shorttitle = {{{GENE-3D}}},
  author = {Maurer, M. and Ba{\~n}{\'o}n Navarro, A. and Dannert, T. and Restelli, M. and Hindenlang, F. and G{\"o}rler, T. and Told, D. and Jarema, D. and Merlo, G. and Jenko, F.},
  year = 2020,
  month = nov,
  journal = {J. Comput. Phys.},
  volume = {420},
  pages = {109694},
  issn = {00219991},
  doi = {10.1016/j.jcp.2020.109694},
  urldate = {2025-09-09},
  langid = {english}
}

@article{McMillan2010,
  title = {System {{Size Effects}} on {{Gyrokinetic Turbulence}}},
  author = {McMillan, B. F. and Lapillonne, X. and Brunner, S. and Villard, L. and Jolliet, S. and Bottino, A. and G{\"o}rler, T. and Jenko, F.},
  year = 2010,
  month = oct,
  journal = {Phys. Rev. Lett.},
  volume = {105},
  number = {15},
  pages = {155001},
  issn = {0031-9007, 1079-7114},
  doi = {10.1103/PhysRevLett.105.155001},
  urldate = {2026-06-11},
  copyright = {http://link.aps.org/licenses/aps-default-license},
  langid = {english}
}

@article{Murakami2004,
  title = {Effect of {{Neoclassical Transport Optimization}} on {{Energetic Ion Confinement}} in {{LHD}}},
  author = {Murakami, S. and Yamada, H. and Sasao, M. and Isobe, M. and Ozaki, T. and Saida, T. and Goncharov, P. and Lyon, J. F. and Osakabe, M. and Seki, T. and Takeiri, Y. and Oka, Y. and Tumori, K. and Ikeda, K. and Mutoh, T. and Kumazawa, R. and Saito, K. and Torii, Y. and Watari, T. and Wakasa, A. and Watanabe, K. Y. and Funaba, H. and Yokoyama, M.},
  year = 2004,
  month = sep,
  journal = {Fusion Sci. Technol.},
  volume = {46},
  number = {2},
  pages = {241--247},
  issn = {1536-1055, 1943-7641},
  doi = {10.13182/FST04-A561},
  urldate = {2026-05-26},
  langid = {english}
}

@article{Nordman1990,
  title = {Simulation of Toroidal Drift Mode Turbulence Driven by Temperature Gradients and Electron Trapping},
  author = {Nordman, H. and Weiland, J. and Jarm{\'e}n, A.},
  year = 1990,
  month = jun,
  journal = {Nucl. Fusion},
  volume = {30},
  number = {6},
  pages = {983--996},
  issn = {0029-5515, 1741-4326},
  doi = {10.1088/0029-5515/30/6/001},
  urldate = {2026-05-28}
}

@article{Sanchez2021,
  title = {Gyrokinetic Simulations in Stellarators Using Different Computational Domains},
  author = {S{\'a}nchez, E. and {Garc{\'i}a-Rega{\~n}a}, J.M. and Ba{\~n}{\'o}n Navarro, A. and Proll, J.H.E. and Mora Moreno, C. and {Gonz{\'a}lez-Jerez}, A. and Calvo, I. and Kleiber, R. and Riemann, J. and Smoniewski, J. and Barnes, M. and Parra, F.I.},
  year = 2021,
  month = nov,
  journal = {Nucl. Fusion},
  volume = {61},
  number = {11},
  pages = {116074},
  issn = {0029-5515, 1741-4326},
  doi = {10.1088/1741-4326/ac2a87},
  urldate = {2025-04-22}
}

@article{Sanchez2023,
  title = {Instabilities and Turbulence in Stellarators from the Perspective of Global Codes},
  author = {S{\'a}nchez, E. and Ba{\~n}{\'o}n Navarro, A. and Wilms, F. and Borchardt, M. and Kleiber, R. and Jenko, F.},
  year = 2023,
  month = apr,
  journal = {Nucl. Fusion},
  volume = {63},
  number = {4},
  pages = {046013},
  issn = {0029-5515, 1741-4326},
  doi = {10.1088/1741-4326/acb44e},
  urldate = {2026-06-10}
}

@misc{Sengupta2026,
  title = {Periodic {{Korteweg}}-de {{Vries}} Soliton Potentials Generate Quasisymmetric Magnetic Fields},
  author = {Sengupta, W. and Nikulsin, N. and Buller, S. and Madan, R. and Paul, E. J. and Nies, R. and Kaptanoglu, A. A. and Hudson, S. R. and Bhattacharjee, A.},
  year = 2026,
  month = apr,
  number = {arXiv:2302.13924},
  eprint = {2302.13924},
  primaryclass = {physics.plasm-ph},
  publisher = {arXiv},
  doi = {10.48550/arXiv.2302.13924},
  urldate = {2026-09-20},
  archiveprefix = {arXiv}
}

@article{Singh2023,
  title = {Gyrokinetic Simulations of Electrostatic Microturbulence in {{ADITYA-U}} Tokamak},
  author = {Singh, Tajinder and Sharma, Deepti and Macwan, Tanmay and Sharma, Sarveshwar and Ghosh, Joydeep and Sen, Abhijit and Lin, Zhihong and Kuley, Animesh},
  year = 2023,
  month = may,
  journal = {Nucl. Fusion},
  volume = {63},
  number = {5},
  pages = {056008},
  issn = {0029-5515, 1741-4326},
  doi = {10.1088/1741-4326/acc344},
  urldate = {2026-05-19}
}

@phdthesis{Singh2024,
  title = {Measurement and Modeling of Radiation Temperature Fluctuations in the {{HSX}} Stellarator},
  author = {Singh, Luquant},
  year = 2024,
  address = {Madison, WI},
  langid = {english},
  school = {University of Wisconsin--Madison}
}

@article{Smoniewski2025,
  title = {{{TEM}} Turbulence in Simulation and Experiment in Quasisymmetric and Degraded-Symmetry Configurations of the {{HSX}} Stellarator},
  author = {Smoniewski, J and Weir, G M and Pueschel, M J and Likin, K M and Faber, B J and McKinney, I J and Schilling, E and Hillebrecht, H and Geiger, B and Talmadge, J N and Anderson, D T},
  year = 2025,
  month = sep,
  journal = {Plasma Phys. Control. Fusion},
  volume = {67},
  number = {9},
  pages = {095009},
  issn = {0741-3335, 1361-6587},
  doi = {10.1088/1361-6587/adfe91},
  urldate = {2026-04-15},
  langid = {english}
}

@article{Terry2000,
  title = {Suppression of Turbulence and Transport by Sheared Flow},
  author = {Terry, P. W.},
  year = 2000,
  month = jan,
  journal = {Rev. Mod. Phys.},
  volume = {72},
  number = {1},
  pages = {109--165},
  issn = {0034-6861, 1539-0756},
  doi = {10.1103/RevModPhys.72.109},
  urldate = {2026-07-01},
  copyright = {http://link.aps.org/licenses/aps-default-license},
  langid = {english}
}

@article{Villard2010,
  title = {Gyrokinetic Simulations of Turbulent Transport: Size Scaling and Chaotic Behaviour},
  shorttitle = {Gyrokinetic Simulations of Turbulent Transport},
  author = {Villard, L and Bottino, A and Brunner, S and Casati, A and Chowdhury, J and Dannert, T and Ganesh, R and Garbet, X and G{\"o}rler, T and Grandgirard, V and Hatzky, R and Idomura, Y and Jenko, F and Jolliet, S and Aghdam, S Khosh and Lapillonne, X and Latu, G and McMillan, B F and Merz, F and Sarazin, Y and Tran, T M and Vernay, T},
  year = 2010,
  month = dec,
  journal = {Plasma Phys. Control. Fusion},
  volume = {52},
  number = {12},
  pages = {124038},
  issn = {0741-3335, 1361-6587},
  doi = {10.1088/0741-3335/52/12/124038},
  urldate = {2026-06-25},
  langid = {english}
}

@article{Weir2015,
  title = {Profile Stiffness Measurements in the {{Helically Symmetric}} Experiment and Comparison to Nonlinear Gyrokinetic Calculationsa)},
  author = {Weir, G. M. and Faber, B. J. and Likin, K. M. and Talmadge, J. N. and Anderson, D. T. and Anderson, F. S. B.},
  year = 2015,
  month = may,
  journal = {Phys. Plasmas},
  volume = {22},
  number = {5},
  pages = {056107},
  issn = {1070-664X, 1089-7674},
  doi = {10.1063/1.4921146},
  urldate = {2026-02-06},
  langid = {english}
}

@article{Wilms2021,
  title = {Global Electromagnetic Turbulence Simulations of {{W7-X}}-like Plasmas with {{GENE-3D}}},
  author = {Wilms, Felix and Navarro, Alejandro Ba{\~n}{\'o}n and Merlo, Gabriele and Leppin, Leonhard and G{\"o}rler, Tobias and Dannert, Tilman and Hindenlang, Florian and Jenko, Frank},
  year = 2021,
  month = dec,
  journal = {J. Plasma Phys.},
  volume = {87},
  number = {6},
  pages = {905870604},
  issn = {0022-3778, 1469-7807},
  doi = {10.1017/S0022377821001082},
  urldate = {2026-02-25},
  langid = {english}
}

@article{SunnPedersen2017,
  title = {Key Results from the First Plasma Operation Phase and Outlook for Future Performance in {{Wendelstein}} 7-{{X}}},
  author = {Sunn Pedersen, Thomas and Dinklage, Andreas and Turkin, Yuriy and Wolf, Robert and Bozhenkov, Sergey and Geiger, Joachim and Fuchert, Golo and Bosch, Hans-Stephan and Rahbarnia, Kian and Thomsen, Henning and Neuner, Ulrich and Klinger, Thomas and Langenberg, Andreas and Trimi{\~n}o Mora, Humberto and Kornejew, Petra and Knauer, Jens and Hirsch, Matthias and {the W7-X Team} and Pablant, Novimir},
  year = 2017,
  month = may,
  journal = {Physics of Plasmas},
  volume = {24},
  number = {5},
  pages = {055503},
  issn = {1070-664X, 1089-7674},
  doi = {10.1063/1.4983629},
  urldate = {2026-12-04},
  langid = {english}
}

@article{Komori2006,
  title = {Overview of {{Progress}} in {{LHD Experiments}}},
  author = {Komori, A. and Morisaki, T. and Mutoh, T. and Sakakibara, S. and Takeiri, Y. and Kumazawa, R. and Kubo, S. and Ida, K. and Morita, S. and Narihara, K. and Shimozuma, T. and Tanaka, K. and Watanabe, K. Y. and Yamada, H. and Yoshinuma, M. and Akiyama, T. and Ashikawa, N. and Emoto, M. and Funaba, H. and Goto, M. and Ido, T. and Ikeda, K. and Inagaki, S. and Isobe, M. and Igami, H. and Itoh, K. and Kaneko, O. and Kawahata, K. and Kobuchi, T. and Masuzaki, S. and Matsuoka, K. and Minami, T. and Miyazawa, J. and Muto, S. and Nagayama, Y. and Nakamura, Y. and Nakanishi, H. and Narushima, Y. and Nishimura, K. and Nishiura, M. and Nishizawa, A. and Noda, N. and Ohdachi, S. and Oka, Y. and Osakabe, M. and Ohyabu, N. and Ozaki, T. and Peterson, B. J. and Sagara, A. and Saito, K. and Sakamoto, R. and Sato, K. and Sato, M. and Seki, T. and Shoji, M. and Sudo, S. and Tamura, N. and Toi, K. and Tokuzawa, T. and Tsumori, K. and Uda, T. and Watari, T. and Yamada, I. and Yokoyama, M. and Yoshimura, Y. and Motojima, O. and {LHD Experimental} and Beidler, C. D. and Fujita, T. and Isayama, A. and Sakamoto, Y. and Takenaga, H. and Goncharov, P. and Ishii, K. and Sakamoto, M. and Murakami, S. and Notake, T. and Takeuchi, N. and Okajima, S. and Sasao, M.},
  year = 2006,
  month = aug,
  journal = {Fusion Science and Technology},
  volume = {50},
  number = {2},
  pages = {136--145},
  issn = {1536-1055, 1943-7641},
  doi = {10.13182/FST06-A1229},
  urldate = {2026-12-04},
  langid = {english}
}

\end{document}